\documentclass{aa}  

\usepackage{graphicx}
\usepackage{txfonts}
\usepackage{lipsum}
\usepackage{subcaption} 
\usepackage{lscape} 
\usepackage{placeins} 
\usepackage{hyperref}
\usepackage{xcolor}

\begin{document}

\newcommand{\TotalClusters}{12\,495}
\newcommand{\TotalClustersHighQL}{7\,212}
\newcommand{\TotalNewClusters}{?unknown?}
\newcommand{\TotalNewClustersHighQL}{?unknown?}

\newcommand{\TotalSplitClusters}{11}

\newcommand{\msun}{M$_\odot$}
\newcommand{\citeme}{\textbf{CITEME}}
\newcommand{\gaia}{\emph{Gaia}}

\defcitealias{HuntReffert_2023}{HR23}
\defcitealias{HuntReffert_2024}{HR24}
\defcitealias{VasilievBaumgardt_2021}{VB21}
\defcitealias{RatzenbockGrossschedl_2023a}{R23}
\defcitealias{RottensteinerRatzenbock_2026}{R26}
\defcitealias{PerrenPera_2023}{UCC}
\defcitealias{He_2026}{He26}
\defcitealias{GaiaCollaborationCastro-Ginard_2026}{DR4-DPAC}
\defcitealias{OliverBuck_2026}{Astrolink-I}
\defcitealias{Bica_2008}{B08}
\defcitealias{Pace_2025}{LVDB}


\title{The catalogue of clusters, associations, and tidal streams.\thanks{Data are available at \href{https://zenodo.org/records/25562149}{zenodo.org/records/25562149} or at \href{https://ccats.io}{ccats.io}}}

\subtitle{I. An initial catalogue of clusters in \emph{Gaia} DR4}

\author{
    Emily L. Hunt\inst{\ref{univie}}\corrauth{emily.lauren.hunt@univie.ac.at}
    \and 
    Alena Rottensteiner\inst{\ref{univie}}\email{alena.kristina.rottensteiner@univie.ac.at}
    \and
    Cameren Swiggum\inst{\ref{cfa}}\email{cameren.swiggum@cfa.harvard.edu}                
    \and
    Anna Beer\inst{\ref{wvpu}}\email{anna.beer@webster.ac.at}                       
    \and
    Lilly A. Kormann\inst{\ref{univie}}\email{lilly.kormann@univie.ac.at}
    \and
    Laxman Kanagaratnam\inst{\ref{univie}}\email{laxman.kanagaratnam@univie.ac.at}
    \and 
    Janine S. Jochum\inst{\ref{univie}}\email{janine.jochum@univie.ac.at}
    \and
    Chiara C. Bührer\inst{\ref{univie}}\email{a12313188@unet.univie.ac.at}
    \and
    Fabian Ertl\inst{\ref{univie}}\email{fabian.ertl@univie.ac.at}
    \and
    Guimei Liu\inst{\ref{univie},\ref{guimei1},\ref{guimei2}}\email{guimeil25@univie.ac.at}
    \and
    Michelangelo Pantaleoni González\inst{\ref{univie}}\email{michelangelo.pantaleoni@univie.ac.at}         
    \and
    Lotta Sonntag\inst{\ref{univie}}\email{marie.lotta.sonntag@univie.ac.at}
    \and
    Nora Wagner\inst{\ref{univie}}\email{nora.wagner@univie.ac.at}                    
    \and
    Jo\~ao Alves\inst{\ref{univie},\ref{datasci}}\email{joao.alves@univie.ac.at}     
    \and 
    Sebastian Hutschenreuter\inst{\ref{univie}}\email{sebastian.hutschenreuter@univie.ac.at}       
    \and
    Efrem Maconi\inst{\ref{univie}}\email{efrem.maconi@univie.ac.at}                    
}

\institute{University of Vienna, Department of Astrophysics, T\"urkenschanzstrasse 17, 1180 Wien, Austria\label{univie}
\and
centre for Astrophysics | Harvard \& Smithsonian, 60 Garden St., Cambridge, MA 02138, USA\label{cfa}
\and
Webster Vienna Private University, Praterstr. 23, 1020 Vienna, Austria\label{wvpu}
\and
XinJiang Astronomical Observatory, Chinese Academy of Sciences,150 Science 1-Street, Urumqi, Xinjiang 830011, China\label{guimei1}
\and
School of Astronomy and Space Science, University of Chinese Academy of Sciences, No. 19A, Yuquan Road, Beijing 100049, China\label{guimei2}
\and
University of Vienna, Research Network Data Science at Uni Vienna, Kolingasse 14--16, 1090 Wien, Austria\label{datasci}
}

\date{Received 23 December 2026; Accepted ??}

\abstract
{Star clusters, stellar streams, and associations are a cornerstone of stellar and galactic astrophysics. From tracing galaxy structure to calibrating stellar physics, accurate cluster catalogues are essential to underpin a multitude of core science. In this work, we present a catalogue of 12\,495 star clusters and streams created from Gaia DR4. We introduce and apply a novel clustering algorithm with significantly improved noise rejection statistics to a billion stars, including applying a new parallax scaling technique that dramatically improves our detection of distant clusters. Within the local kpc, our catalogue contains a wealth of associations, open clusters, and disk streams. At greater distances, we recover 167 Milky Way globular clusters with membership lists down to G=20, and discover 3\,705 candidate new open clusters, 1\,060 of which are in our recommended high-quality sample. Combined with the astrometric precision of Gaia DR4, our catalogue is particularly well-suited to tracing Galactic structure. Further out across the void, and despite our original target only being the Milky Way, we recover 356 clusters in the LMC and SMC, 74 of which are likely globular clusters. We recover seven globular clusters associated with the Sagittarius dwarf, 25 Local Group dwarf galaxies, and 21 galaxies in Gaia data. All membership lists and basic cluster parameters are public and ready for use by the community. Our catalogue presents a new, homogeneous, Gaia-era view of the stellar populations not just in the Milky Way, but across the Local Group. This paper is the first in a planned Catalogue of Clusters, Associations, and Tidal Streams (CCATS) paper series that will utilise upcoming datasets to expand and solidify the local cluster, stream, and association populations.}

\keywords{Galaxy: stellar content -- open clusters and associations: general -- Methods: data analysis -- Catalogues -- Astrometry}

\maketitle

\nolinenumbers


\section{Introduction}\label{sec:introduction}

\begin{figure*}
    \centering
    \includegraphics[width=\linewidth]{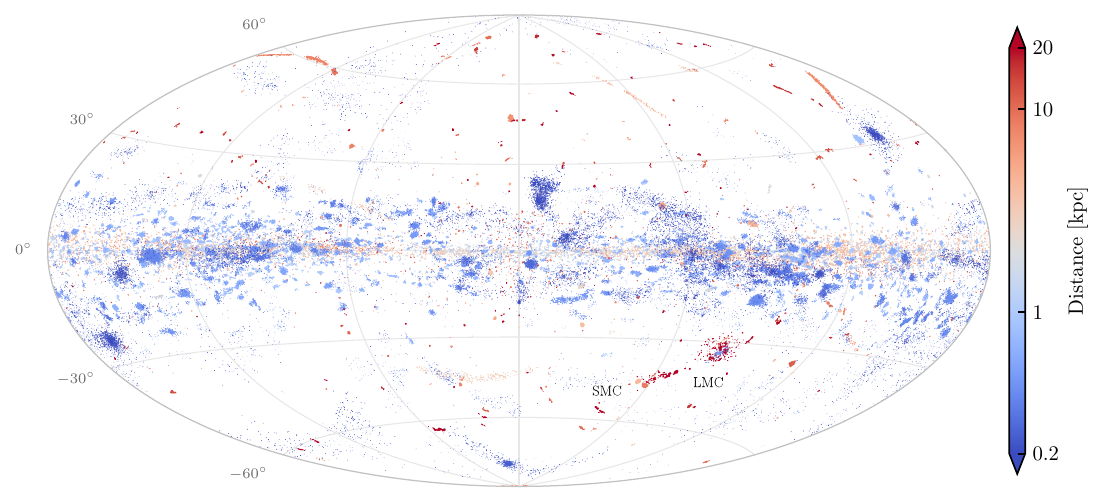}
    \caption{All-sky view of all CCATS objects, coloured by distance. An interactive version of this figure is available at \href{https://ccats.io/explore}{ccats.io/explore}.}    \label{fig:allsky}
\end{figure*}

Although most stars orbit their host galaxy alone, a small fraction of the stars inside galaxies are contained within stellar clusters of some kind. Star clusters contain stars that formed in the past in the same giant molecular cloud, and at almost exactly the same time. 
Now, with the benefit of vast, modern Galactic datasets, we know of thousands of star clusters in the Milky Way alone \citep{Cantat-Gaudin_2022}. They are divided into four types: globular clusters (GCs), open clusters (OCs), associations, and stellar streams.

The present-day properties of star clusters offer clues about their birth environments: GCs formed from especially dense clouds of molecular gas, creating massive star clusters between hundreds and millions of solar masses \citep{KrauseOffner_2020}. Around the Milky Way, the around 200 known GCs \citep{VasilievBaumgardt_2021} are predominantly relics of the early Universe where such extreme star formation sites were more common. In contrast, the present-day cluster population of the Milky Way is mostly made up of thousands of young (up to a few 100 Myr) OCs with sizes between around a hundred to a few thousand solar masses. Due to their low mass, these clusters are much more weakly bound and disperse more quickly into the field \citep{PortegiesZwartMcMillan_2010,Cantat-Gaudin_2022}. Not all star clusters form with enough mass to survive gas expulsion a few Myr after they form. Such clusters are unbound and often expanding \citep{Wright_2020,AlvesMeingast_2026}, creating sparse associations \footnote{Previously called moving groups by \cite{HuntReffert_2024}; we now call them associations, since they are generally compact, unlike Galactic moving groups, which can reach spiral-arm sizes.} that are far more short-lived than OCs and GCs. Due to their sparseness, associations can generally only be studied within the local kpc.
Owing to their low mass relative to their host galaxies, star clusters gradually lose members to tidal stripping by their host's gravitational potential, through collisions with giant molecular clouds, and mass loss through stellar evolution \citep{PortegiesZwartMcMillan_2010,KrumholzMcKee_2019}. Members lost from a cluster preferentially form long streams or `tidal tails' of stars distributed along the cluster's orbit, until the bound cluster is completely dispersed and only an unbound stellar stream remains. Streams in the Galactic halo and surroundings of GCs have been studied for numerous decades \citep[e.g.][]{Lynden-BellLynden-Bell_1995}, but it was not until the advent of \emph{Gaia} that tidal tails around OCs in the disk and isolated disk streams were first detected \citep{RoserSchilbach_2019,MeingastAlves_2019,TarricqSoubiran_2022,Kos_2024,RatzenbockAlves_2025}.

In spite of their many different types, what all star clusters share in common is their immense value to a diverse range of astrophysical topics. For instance, as young, single-age populations, OCs and associations are useful calibrators of the early stages of stellar and planetary evolution \citep[e.g.][]{ThompsonFrinchaboy_2014,JonesWang_2025}, particularly given the high accuracy with which their ages can be determined compared to single stars \citep{Cantat-Gaudin_2022}. The older GC populations around galaxies trace the formation and evolution of their hosts, with each GC holding valuable information about its origin and the extreme high-mass conditions in which it formed \citep{GrattonBragaglia_2019}. Sometimes spanning across multiple kpc, stellar streams directly trace the Galactic potential, even acting as discovery sites for potential dark matter subhalos \citep{KoposovRix_2010,HuntVasiliev_2025}. These topics and many others make creating accurate catalogues of star clusters extremely important.

Modern datasets have ushered in a renaissance in the study of star clusters and stellar streams. Beginning with large-scale infrared surveys in the 2000s, the number of known OCs, GCs, and stellar streams has increased dramatically \citep[e.g.][]{GrillmairDionatos_2006,FroebrichScholz_2007, KharchenkoPiskunov_2013,MinnitiGeisler_2017}. However, the most consequential turning point was the release of \gaia{} DR2 \citep{GaiaCollaborationBrown_2018}, which provided the first full catalogue of data from the \gaia{} satellite \citep{GaiaCollaborationPrusti_2016}. \gaia{} has allowed for the discovery of thousands of new OCs and associations \citep[e.g.][]{LiuPang_2019,SimLee_2019,Castro-GinardJordi_2020,HeXu_2021}, major improvements to the membership of already-known OCs and GCs \citep[e.g.][]{Cantat-GaudinJordi_2018}, the discovery of new stellar streams \citep[e.g.][]{IbataMalhan_2021}, including young streams within the disk \citep[e.g.][]{MeingastAlves_2019}, and countless other novel results in just over eight years since DR2 \citep{Cantat-Gaudin_2022}. Despite the tremendous impact of \gaia{} DR2 and DR3 \citep{GaiaCollaborationBrown_2021}, \citet[][hereafter HR24]{HuntReffert_2024} estimated that their catalogue of 5647 OCs in the Milky Way only constitutes around 4\% of the total Galactic OC population. The current OC sample is hence strongly biased towards the immediate solar neighbourhood, and it is clear that improved searches, aided by better data, could likely uncover a goldmine of additional clusters out of reach of all previous \gaia{} releases.

With the release of \gaia{} DR4 \citep{GaiaCollaborationBrown_2026}, which constitutes the largest and most accurate stellar catalogue to date, an obvious research idea would be to create an updated catalogue of clusters, based on an all-sky blind search as in \citet[][hereafter HR23]{HuntReffert_2023}. One short-sighted aspect of such an idea is that \gaia{} will soon no longer be the only major survey of the Milky Way. The upcoming Galactic plane survey (GPS) of the Roman Space Telescope will create a catalogue of 20 billion stars towards the Galactic centre \citep{AkesonArmus_2019}, ten times larger than the reliable subset of \gaia{} DR4 in this region, albeit with a much lower initial astrometric precision. At the same time, the recently begun Legacy Survey of Space and Time (LSST) at the Rubin Observatory is set to produce yearly catalogues of around 20 billion stars for at least the next decade \citep{IvezicKahn_2019}. The planned Argus Array will provide a northern-hemisphere LSST equivalent by the end of the decade \citep{LawCorbett_2022}. In addition, non-Galactic surveys -- such as Euclid \citep{EuclidCollaborationMellier_2025} or various Roman high-latitude surveys \citep[e.g.][]{TheHLISProjectInfrastructureTeamAnbajagane_2026} -- will produce vast quantities of legacy data containing a wealth of foreground stars at high latitudes.

Ultimately, while the final \gaia{} data release, DR5, will constitute the end of an incredible era for Milky Way astronomy, the modern era of star cluster science and understanding is still in its infancy. The Milky Way astronomical community is on the cusp of having access to even more large datasets of Galactic stars to mine for clusters and structures. The new, public release of raw astrometric data in \gaia{} DR4, which will be repeated for \gaia{} DR5, offers a particularly attractive astrometric possibility: for stars that new surveys like the LSST or GPS have in common with \gaia{}, joint astrometric fits between \gaia{} archival results and new surveys will achieve significantly higher proper motion accuracy than \gaia{} alone ever will \citep{McKinnonvanderMarel_2026}. \gaia's legacy will live on, and we are likely to see the cadence of exciting data releases become more frequent than once a year, across multiple surveys and wavelength ranges.

In this work, we aim to go one step further than simply the next star cluster catalogue for \gaia{} DR4. Instead, we present the beginning of the Catalogue of Clusters, Associations, and Tidal Streams (CCATS) project. The CCATS project aims to mine data releases from all upcoming astrometric surveys to create a multi-survey catalogue of Galactic stellar clusters and streams, maximising both the cluster completeness in the Milky Way and the legacy value of past, ongoing and future surveys of our Galaxy. In this first work, we demonstrate the feasibility of our aim by providing a curated clustering solution for almost a billion stars from \gaia{} DR4 (Fig.~\ref{fig:allsky}) with an initial public release less than a month after the release of the data. We also present novel methods to improve cluster recovery, including a new clustering algorithm and a method to reduce biases against the detection of distant clusters, in addition to the results of our first analysis on \gaia{} DR4.

\section{Data and quality cuts}\label{sec:data}

For this first instalment of the CCATS project, we present a targeted search for compact star clusters in \gaia{} DR4 \citep{GaiaCollaborationBrown_2026}. DR4 is simultaneously the largest and most precise \gaia{} release yet, while also being the most complicated for end users. DR4's main source table includes solutions from the primary \gaia{} astrometric pipeline as well as pipelines dedicated to non-single stars, sources hidden in the environment of brighter sources, and sources from a dedicated crowded-field pipeline. All pipelines have different astrometric precision and different available quality flags, making the \gaia{} DR4 data selection for clustering more involved than for \gaia{} DR3 \citep{HernandezLindegren_2026}. To aid in selecting data cuts, we performed multiple tests of retrieving known OCs either at the detection limit or missed by \citetalias{HuntReffert_2023}, including extremely distant clusters in the anticentre (Berkeley~29, Saurer~1) and clusters towards the crowded Galactic centre (Ruprecht~134). We began by applying the following cuts to astrometry from any pipeline, cutting to only stars with proper motions and parallaxes as well as those brighter than a magnitude limit that only seemed to add noise and reduce clustering quality:

\begin{enumerate}
    \item $\texttt{phot\_g\_mean\_mag} < 20$
    \item $\texttt{astrometric\_params} > 3$.
\end{enumerate}

We experimented with including sources from the crowded field pipeline for clustering, but found that their astrometric errors were so much higher than those of sources from all other pipelines that crowded field sources only reduced the overall clustering quality. We aim to add member stars from crowded fields to regions that contain them (such as GCs) in future work. For sources from the remaining pipelines, we apply the following cuts. Firstly, for the primary \texttt{all\_source\_astrometry} pipeline that constitutes most stars, we require

\begin{enumerate}
    \item $\texttt{unreliable\_astrometry} = \texttt{False}$
    \item $\texttt{astrometric\_gof\_al} < 5$.
\end{enumerate}

While sources flagged with \texttt{unreliable\_astrometry} may still have useful astrometric solutions \citep{HernandezLindegren_2026}, for clustering, where data purity is exceptionally important for separating clusters from background noise, for our use case it was an extremely helpful cut. Likewise, cutting on the \texttt{astrometric\_gof\_al} flag \citep[which is recommended over cutting on \texttt{ruwe} for \gaia{} DR4, e.g.][]{HernandezLindegren_2026} also improved clustering quality significantly. We chose a relatively high cut of 5 as it appeared to maximise cluster recovery. For `\texttt{gaia\_source\_environment}' sources, which do not include as many quality flags as main sources, we required

\begin{enumerate}
    \item $\texttt{unreliable\_astrometry} = \texttt{Null}$
    \item $\texttt{parallax\_error} < 0.2$.
\end{enumerate}

The column \texttt{unreliable\_astrometry} is only set to \texttt{Null} (`unknown') or \texttt{True} for these sources, with \texttt{True} corresponding to sources with erroneously low error predictions due to astrometric fits contaminated by the star near them \citep{HernandezLindegren_2026}. Likewise, as \texttt{astrometric\_gof\_al} is also unset, we instead applied a relatively strict \texttt{parallax\_error} cut.

For the non-single star pipelines \texttt{nss\_\allowbreak acceleration\_\allowbreak astro}, \texttt{nss\_\allowbreak two\_\allowbreak body\_\allowbreak orbit}, and \texttt{nss\_\allowbreak vim\_\allowbreak fl}, we only required that sources have $\texttt{astrometric\_\allowbreak gof\_\allowbreak al} < 5$. The pipeline \texttt{nss\_\allowbreak multiple\_\allowbreak orbits} does not have \texttt{astrometric\_\allowbreak gof\_\allowbreak al} set, and should anyway only correspond to well-characterised and nearby binaries, so we left these few sources in our dataset without a quality cut. We also applied the fix for the \gaia{} DR4 known issue around missing astrometry of sources from the non-single stars pipeline, ensuring that these stars have astrometric data in our analysis.

In total, these cuts produced a sample of \gaia{} DR4 containing 932\,754\,206 stars. In addition, for our analysis of nearby clusters in a single Cartesian coordinate grid, we also required $\texttt{parallax\_over\_error} > 5$ and $G < 18$, both of which ensured that individual stellar distances were accurate enough to be useful when performing clustering in Cartesian coordinates.

Finally, during initial experiments, we also found that applying the tentative parallax bias correction of \citet{Lindegren_2026} to the data we cluster on was beneficial for the quality of our clustering results, particularly for distant clusters that have a parallax dispersion limited by the noise floor of \gaia{} DR4. The tentative parallax bias was only estimated for sources from the primary astrometric pipeline of \gaia{}; for all other astrometric origins, we instead apply the mean tentative parallax bias of all primary sources within a given clustering field, given that \citet{FabriciusBabusiaux_2026} find that the \gaia{} source environment pipeline appears to have a similar parallax bias to sources from the primary pipeline.

\section{A novel clustering algorithm}\label{sec:algorithm}

Motivated by the high false positive rate of many current clustering algorithms for star cluster recovery \citep{HuntReffert_2021,ZuckerPeek_2022}, in this section, we present a new clustering algorithm that extends methods introduced in \cite{HuntReffert_2021} into a fully fledged algorithm. We aim to publish a stand-alone paper describing this algorithm with an accompanying open-source implementation as soon as feasibly possible. However, in lieu of this not being achieved in time for \gaia{} DR4, we briefly describe the algorithm here, and leave a comprehensive overview of it to an upcoming work (Hunt \emph{et al.}, in prep).

\subsection{Background: the current methods for blind cluster searches in the Milky Way}\label{sec:algorithm:background}

\begin{figure}[t]
    \centering
    \includegraphics[width=\columnwidth]{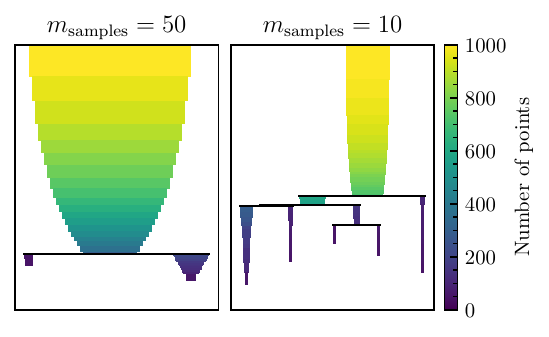}
    \caption{Example of two HDBSCAN cluster dendrograms for a 2D box containing 1000 uniformly distributed points. The panels show runs with different $m_\text{samples}$ values. All splits of the dendrogram correspond to excessive splits that identify clusters where the ground truth is that none should exist. Dendrogram branches are shaded by the number of points in each branch.  
    \label{fig:hdbscan_dendrograms}}
\end{figure}


Since the advent of \gaia{} DR2, the primary method used to detect new star clusters has overwhelmingly become clustering algorithms \citep{Cantat-GaudinJordi_2018,Castro-GinardJordi_2018,Castro-GinardJordi_2020,Castro-GinardJordi_2022,LiuPang_2019,HeXu_2021,li_lisc_2022,chi_identify_2022,chi_lisc_2023,chi_blind_2023}. We do not aim to review their application to \gaia{} data fully here, and refer keen readers to \cite{HuntReffert_2021} for such a review; instead, we will briefly introduce them to aid in understanding of later sections.

Clustering algorithms are an unsupervised machine learning technique that automatically extracts clusters from point cloud data like \gaia{}. However, most clustering algorithms are not suitable for \gaia{} data for a number of reasons. Firstly, the vast majority of the dataset \citepalias[around 99.9\%,][]{HuntReffert_2023} is not in a cluster, and is a so-called `noise point' that must be discarded. Secondly, the shapes and number of clusters in \gaia{} data are often complex and not known ahead of time, so algorithms that restrict to only certain shapes of cluster or require specifying a number of clusters are inappropriate. Finally, \gaia{} data is too large for many algorithms, and generally only algorithms with $\mathcal{O}(n\log n)$ time complexity are fast enough to process it at scale, which excludes many otherwise popular hierarchical algorithms with $\mathcal{O}(n^2)$ or $\mathcal{O}(n^3)$ time complexity from contention. So-called density-based clustering algorithms can both classify points as noise and have a best-case $\mathcal{O}(n\log n)$ time complexity, making them ideally suited for star cluster detection in the \gaia{} era \citep{HuntReffert_2021}.

Density-based clustering algorithms operate on the principle that the distances between points are a good proxy for the local density in a given region of a dataset. Nearest-neighbour distances, also known as $k$-distances when to the $k^\text{th}$ nearest neighbour, can be computed for datasets even with high dimensionality (e.g. $d=5$) and can be computed in $\mathcal{O}(n\log n)$ time complexity. This contrasts with other density estimation techniques like kernel density estimation, which has $\mathcal{O}(n^2)$ time complexity and is poorly suited to datasets with $d>2$.

The first density-based clustering algorithm applied to \gaia{} data was the Density-based Spatial Clustering of Applications with Noise (DBSCAN) algorithm \citep{Ester_DBSCAN_1996} in the work of \cite{Castro-GinardJordi_2018}. DBSCAN has two primary parameters: $m_\text{samples}$, which corresponds to the $k^\text{th}$ nearest neighbour distance used to estimate density\footnote{Throughout this work, we use $m_\text{samples}\equiv k^\text{th}$ nearest neighbour distance, i.e. taking $k$ as not being self-inclusive.}, and $\varepsilon$, a user-defined minimum density threshold that at least $m_\text{samples}$ neighbouring points must pass for them to be grouped into a cluster. Higher or lower $\varepsilon$ values will report more or less of a dataset into clusters, and higher or lower $m_\text{samples}$ values act like a `smoothing' parameter, with higher values forcing clusters to be at least $\varepsilon$-dense within a larger local radius \citep{DBSCAN_revisited_2017}.

The key disadvantage of DBSCAN is that it has a global density threshold. Hierarchical DBSCAN \citep[HDBSCAN,][]{HDBSCAN_2013} aims to address this limitation by regarding the hierarchy of density-based clusters across all density levels and then selecting only the 'best' clusters, which are most stable across varying $\varepsilon$-values. HDBSCAN has also seen success on \gaia{} data \citep[e.g.][]{kounkel_untangling_2019,KerrRizzuto_2021}, and was the algorithm used in \citetalias{HuntReffert_2023}. 

HDBSCAN works based on a number of steps. Firstly, a minimum spanning tree of the full dataset is constructed based on mutual reachability distances between points. The mutual reachability distance is the maximum of either the distance between two points or the $k$-distance of each point. Mutual reachability trees have been theoretically shown to be better representations of the density structure of a dataset than simple minimum spanning trees \citep{EldridgeBelkin_MRD_proof_2015}. Next, HDBSCAN uses edges from the tree in order of largest edge to smallest, constructing a hierarchical tree-based (or `dendrogram') representation of a dataset akin to the Robust Single Linkage method \citep{Chaudhuri_RobustSingleLinkage_2010}. 
On this density-connected clustering hierarchy, different cuts, i.e., ways to extract a flat clustering from the tree are possible~\cite{ship}.
E.g., thresholding the tree at a single $k$-distance value is mathematically equivalent to DBSCAN \citep{HDBSCAN_2013} and yields clusters with a given minimum density. 
HDBSCAN, in contrast, aims at stable clusters that can have different levels of density.
To simplify the clustering and avoid yielding very many small clusters, leaves of the tree with fewer than a user-defined minimum cluster size ($m_\text{clSize}$) points are pruned from the tree. 
The cluster selection on the condensed tree is a criterion termed `excess of mass' (EoM), which selects clusters as the most stable nodes of the tree regardless of local density level.

In practice, EoM clustering is often inappropriate for \gaia{} data. As the magnitude of proper motions decreases with decreasing parallaxes, \gaia{} data in any given direction always contains a large `peak' of stars at $\varpi \sim 0$, which is often grouped together into one large cluster by HDBSCAN EoM clustering. While such a peak is a `cluster' in the statistical sense, it is not a useful astrophysical cluster. The \cite{McInnesHealy_2017} implementation of HDBSCAN also includes a `leaf' cluster selection method that selects final clusters as the `leaves' of the HDBSCAN condensed tree (i.e., those nodes with no descendants). Leaf cluster selection produces a more fine-grained clustering that removes such peaks around $\varpi \sim 0$, and that is almost always more useful for detecting star clusters than EoM \citep{HuntReffert_2021}. However, such leaves have no guarantee of cluster stability, and their size is highly dependent on the value of $m_\text{clSize}$.

The lack of a cluster stability guarantee is a further problem with leaf clustering on high-noise datasets like \gaia{}. After a range of tests, \cite{HuntReffert_2021} noted that almost all clusters reported by HDBSCAN on highly noisy data appeared to be false positives -- leaves of the tree that did not correspond to real clusters. EoM clustering fared no better. Figure~\ref{fig:hdbscan_dendrograms} shows two clustering dendrograms from HDBSCAN applied to a box of unclustered uniform noise, which (depending on clustering parameters) still contain splits and structure in their trees despite the fact that the ground truth tree only has a single branch. Similarly, \cite{ZuckerPeek_2022} also showed that many of the strings identified by \cite{kounkel_untangling_2019} and \cite{kounkel_untangling_galaxy_2020} using HDBSCAN also appear to be false positives. To deal with this issue, \cite{HuntReffert_2021} introduced a cluster significance test (CST), which compared the $k$-distance distribution of the nearest $n_\text{noise}$ points surrounding a cluster against the $k$-distance distribution of cluster member stars against each other in isolation (i.e. disregarding field points). HDBSCAN combined with the CST was successfully used in \citetalias{HuntReffert_2023} to detect 7167 clusters in \gaia{} DR3 data and construct the largest (at the time) cluster catalogue to date. 

A number of disadvantages persist around the approach of HDBSCAN leaf clustering in combination with the CST. Firstly, \citetalias{HuntReffert_2023} had to run HDBSCAN at four different $m_\text{clSize}$ values of 10, 20, 40, and 80 to adequately detect clusters of varying sizes with the leaf selection strategy. These results were mostly merged by hand, which will become exponentially more difficult to repeat for future, larger datasets. Secondly, while the effectiveness of the CST was empirically evident, its underlying statistical foundations were not fully understood. \cite{HuntReffert_2021} noted that comparing the direct $k$-distances of cluster members to a cluster's surroundings was futile, as leaves of a branch of the dendrogram tree are always denser than their surroundings, even if a given false positive leaf is simply random noise. Effectively, this comparison amounts to comparing two non-independent samples of $k$-distances to one another. Statistical comparisons of dependent samples are extremely challenging \citep{ivezic_statistics_data_2020}. Instead, at least for 5D \gaia{} data, \cite{HuntReffert_2021} noted that comparing `internal' $k$-distances (i.e. distances between points within a cluster) against `external' $k$-distances of the points around a cluster seemed to, for some reason, act as a fairer comparison, with the `internal' $k$-distances of a false positive cluster having a similar median distance to the `external' distances of points around them. 

In the next section, we show that this was a lucky coincidence that applies only to five-dimensional data. We formalise why the CST worked, and introduce a new clustering algorithm that solidifies the coincidental clustering foundation of \citetalias{HuntReffert_2023} with a novel clustering algorithm relevant to many scientific datasets.

\subsection{New clustering algorithm}\label{sec:algorithm:new-algorithm}

\begin{figure}[t]
    \centering
    \includegraphics[width=\columnwidth]{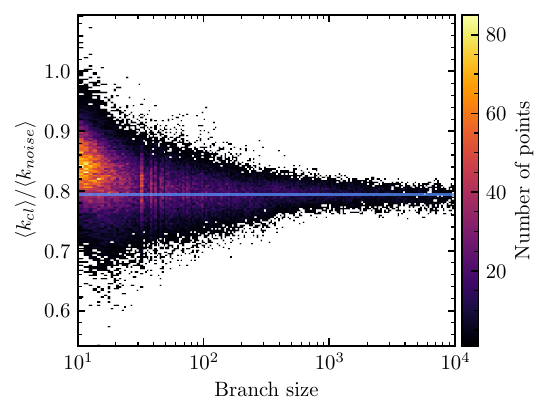}
    \caption{Ratio between mean cluster $k^\text{th}$ nearest neighbour distance and mean neighbouring point nearest neighbour distance, based on ten simulations of a box containing 250\,000 uniformly distributed points. The example shown is for 2D data with $k_\text{min}=10$, $m_\text{clSize}=10$, showing stability across four orders of magnitude in branch (i.e. cluster) size. The horizontal line shows the weighted mean value of $\approx${}0.795.
    \label{fig:panleo_branch_mean}}
\end{figure}

\begin{figure}[t]
    \centering
    \includegraphics[width=\columnwidth]{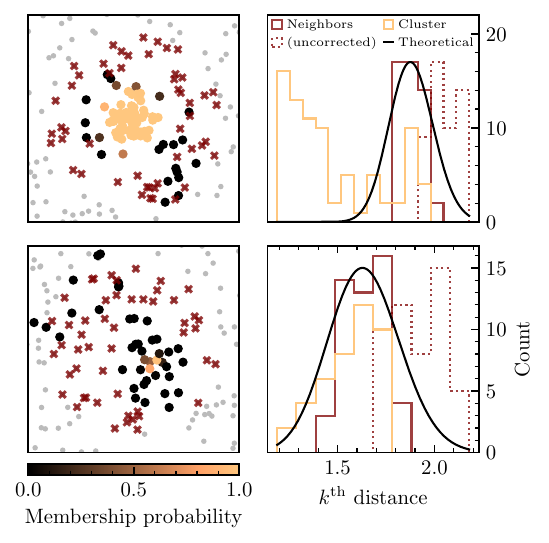}
    \caption{Example of the nearest neighbour distributions that PANLEO cluster significances are calculated from. The rows show an example real and fake cluster from Fig.~\ref{fig:panleo_dendrogram}, respectively. The left column shows the identified cluster members shaded by membership probability (large circles), background noise (small grey circles), and neighbouring points used for the statistical density test (burgundy crosses). The right column shows the $k^\text{th}$ nearest neighbour distance of each candidate cluster (yellow) and its neighbouring points (burgundy), where the dotted and solid burgundy lines distinguish between the raw neighbour point nearest neighbour distances and those scaled by the ratio identified in Fig.~\ref{fig:panleo_branch_mean} for 2D data with the given algorithm parameters. The black curve shows the expected neighbouring point nearest neighbour distribution based on Eqn.~\ref{eqn:nn_distribution}
    \label{fig:panleo_nn_distribution}}
\end{figure}

\begin{figure}[t]
    \centering
    \includegraphics[width=\columnwidth]{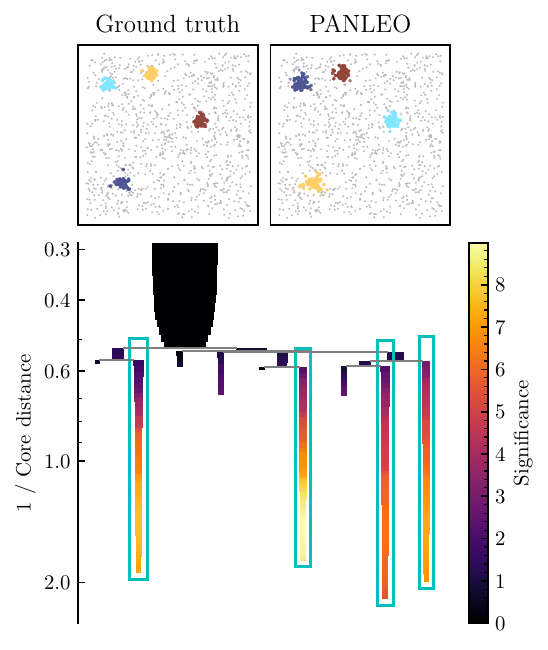}
    \caption{Example of applying PANLEO to a simple 2D dataset containing four clusters (top row), with a PANLEO significance threshold $s \geq 3$. Cluster colours are arbitrary in each upper plot. The lower plot shows the resulting PANLEO cluster dendrogram shaded by cluster significance, with the four selected clusters indicated by cyan squares.
    \label{fig:panleo_dendrogram}}
\end{figure}

As Fig.~\ref{fig:hdbscan_dendrograms} shows, cluster trees produced by hierarchical density-based algorithms such as HDBSCAN do not necessarily correspond to physically real density structure. Mutual reachability trees, despite being an optimal way to represent the density-\textit{connectivity} of a dataset \citep{EldridgeBelkin_MRD_proof_2015}, do not necessarily correspond to physically real clusters. Conceptually, this is because noise is not neatly ordered: through random statistical chance, noisy data includes regions of high and low density. The $k$-distance distribution of uniformly distributed points has an analytical form given by a Gamma distribution on $x^d$ \citep{Thompson_NN_distances_1956}, which is:
\begin{equation}
P(x) = \frac{d}{\Gamma(k)} \lambda ^ k x^{kd-1} e^{-\lambda x^d}
\label{eqn:nn_distribution}
\end{equation}
\noindent
for $x>0$ which corresponds to the $k$-distance of points, $d$ the number of dimensions of the dataset, $\Gamma$ is the gamma function, and $k$ an integer equal to $m_\text{samples}$. $\lambda$ is a constant relating to the density $\rho$, given by
\begin{equation}
\lambda = \frac{\rho \pi^{\frac{d}{2}}}{\Gamma\left(\frac{d}{2} + 1 \right)}.
\end{equation}
As a thought experiment, consider a small cluster embedded in uniform noise that is only 10\% denser than the noise around it. It is still desirable for clustering algorithms to be able to detect clusters with such a low density contrast; in a density-based context, this would require setting $m_\text{samples}$ low to maximise the sensitivity of the algorithm to sparse structure (analogous to the right panel of Fig.~\ref{fig:hdbscan_dendrograms}). Such a highly split dendrogram that can detect sparse clusters will also partition the background uniform noise into many dendrogram branches, splitting the neat $k$-distance PDF of Eqn.~\ref{eqn:nn_distribution} into many sub-hierarchies of varying density levels, which must be removed.

We discovered, potentially for the first time\footnote{A common trope in applied sciences is the accidental re-discovery of phenomena already known in theoretical fields. To the best of our knowledge, this concept is new, but this may not be the case.}, a useful property of condensed cluster trees that explains why the CST worked. In short, a given mutual reachability tree dendrogram always appears to split when the ratio between a branch's mean $k$-distance and its parents crosses below a constant value. Empirically, this appears to be a fundamental property of mutual reachability trees robust across multiple orders of magnitude in branch size, and, when measured in a small local space that is locally uniform, it appears robust for different noise distributions. The ratio in cluster to neighbouring point density before a dendrogram branch is split appears to depend on $m_\text{samples}$, $d$, $n_\text{noise}$, and $m_\text{clSize}$. Fig.~\ref{fig:panleo_branch_mean} shows an example simulation of the ratio at which splitting occurs for ten trials of large uniform point boxes in 2D. Aside from branches that approach $m_\text{clSize}$ in size, for which there is a slight upward bias, this ratio is constant across multiple orders of magnitude. 

This finding makes it possible to explain why the CST worked only in five dimensions. Although unpublished, during the preparation of \cite{HuntReffert_2021}, it was noted that the CST seemed very overconfident for $d<5$. By sheer chance, the ratio between the `internal' and surrounding field nearest neighbour distances in 5D happens to be close to the true ratio for 5D data with $m_\text{clSize}=m_\text{samples}=10$, which is 0.8972. The ratio for 2D data (0.795) is much lower than this, causing an overconfidence bias in the CST on 2D data that was observed in \cite{HuntReffert_2021}. Armed with this new information, we create a new clustering algorithm inspired by the CST but with a significantly better-grounded foundation.

Our new algorithm, Probabilistic And Noise-optimized clustering: Locally-uniform noisE apprOximation (PANLEO) is based on the same mutual reachability cluster tree as HDBSCAN, except that cluster selection is performed in a new, statistically motivated way. Firstly, the expected dendrogram ratio $R_d$ is simulated (although an analytical form or approximation may exist) given user parameters $d$, $m_\text{samples}$, and $m_\text{clSize}$ for uniform noise. Next, assuming that a branch corresponds to a real cluster, we search for its $n_\text{noise}$ nearest non-member neighbouring points. The distribution of $k$-distances for the non-member neighbouring points is scaled by the correction factor $R_d$. Since root nodes at the top of the tree, by definition, have no neighbours (as they encompass the entire dataset), and to allow for faster computation times by processing less of the tree when it is known a priori that clusters should be below a certain size, we introduce a max cluster size $m_\text{clSizeMax}$. Then, for each branch and set of non-member neighbour points, we compute the probability via Student's t-test \citep{student_t_test_1908} that a given set of cluster nearest neighbour distances has the same mean distance as the ($R_d$-corrected) non-member points around it. We compute the p-value that this is the case, and convert these p-values into z-scores for easier user interaction based on significance scores $s$ for each cluster. Optionally, we also recompute the $s$-values along each branch by recomputing the t-test for each removed point. This process gives a significance measure across each branch, usually peaking at the bottom of branches once falsely assigned noise members are discarded.

Computationally, finding non-member neighbouring points is relatively fast, as a graph of nearest neighbour distances is already computed earlier in PANLEO to build the mutual reachability tree. t-tests can also be computed quickly. Although the t-test can only be applied to samples of Gaussian-distributed data with matching variances between each sample population, a simple t-test appears valid and relatively unbiased, as Eqn.~\ref{eqn:nn_distribution} tends towards a Gaussian distribution for high $k$ values (e.g. $k=10$), and due to the dendrogram's property of always cutting at the same $R_d$ value, false positives always have a similar variance to the neighbouring points around them.

Figure~\ref{fig:panleo_nn_distribution} shows an example of the non-member neighbour finding code we use for a true positive and a false positive cluster. For the false positive, it is clear that scaling the nearest neighbour distribution by $R_d$ causes it to line up with the distribution of cluster points.

The final task is to select clusters from the significance-measure dendrogram. As a simple first approach, we assume that the most stable clusters in the hierarchy are those with the highest significance. Hence, we sort the list of branches in descending significance order, and select them for the final clustering result. As each branch is selected, all parents and children of the branch (if any) are removed from the list of valid branches, until a selection of deduplicated branches is created. We also add a minimum significance $s_\text{min}$ parameter, of which branches with $s<s_\text{min}$ are not selected in the final clustering. Figure~\ref{fig:panleo_dendrogram} shows an example of such a process, correctly selecting four clusters from a simple noisy dataset. In comparison, HDBSCAN leaf clustering of such a dataset would report an additional five false-positive clusters.

To improve cluster selection for complex dendrograms, we also add an option to test if splitting clusters into their nearest children (or merging them with their parent) would produce a cluster tree with a higher overall statistical significance. This option is usually beneficial, and we leave it as a default choice in PANLEO. We optimise the tree in a two-step process. Firstly, we consider splitting candidate clusters into their child clusters, and compute the combined significance of the new split tree $s_\text{split}$ based on the significances of its $n$ children $s_i$ using Stouffer's z-score method \citep{stouffer_z_score_1949}:
\begin{equation}
    s_\text{split} \approx \frac{\sum_{i=1}^{n} s_i}{\sqrt{n}}
\end{equation}
\noindent
and accept the candidate split when the parent cluster's significance $s_\text{parent}<s_\text{split}$. Then, to consider cluster merges, we repeat this process backwards up the tree, beginning from the lowest node in the tree.

Equation~\ref{eqn:nn_distribution} and the non-member neighbouring points also offer an attractive way to compute membership probabilities. For each point in the cluster, we calculate its membership probability as the binomial tail probability that a point would be drawn from a distribution following Eqn.~\ref{eqn:nn_distribution}, with a mean equal to the mean of the neighbouring points. Figure~\ref{fig:panleo_nn_distribution} shows this for a true and false cluster, respectively, also showing how non-members assigned by the dendrogram process have low or zero membership probabilities, further improving PANLEO's cluster memberships against competing algorithms such as HDBSCAN.

In terms of runtime, at the time of writing, PANLEO is around one to two orders of magnitude faster than the \texttt{scikit-learn} implementation of HDBSCAN for many datasets, even though all neighbour significance processing is currently single-threaded due to limitations of Python's Global Interpreter Lock. This is largely due to a number of extremely fast implementations of intermediate clustering products that are now available. To construct the mutual reachability tree, we use the library \texttt{quitefastmst}\footnote{\url{https://github.com/gagolews/quitefastmst}} (which is in fact the fastest solution that we found), originally developed as the backend for the Lumbermark algorithm \citep{Gagolewski_2026}. For constructing the cluster tree, we use the C API of PLSCAN \citep{BotMcInnes_2025}. We aim to rewrite the statistical code of PANLEO in multi-threaded C or Rust code before its release, which will improve runtimes further.

In summary, the algorithm shares the $m_\text{samples}$ and $m_\text{clSize}$ parameters of HDBSCAN, but adds a few additional parameters. The parameters are, however, relatively intuitive to set. The algorithm appears to be less sensitive to $m_\text{clSize}$ than HDBSCAN, and this parameter mostly exists in PANLEO for computational efficiency reasons to simplify the cluster tree. $m_\text{clSizeMax}$ similarly mostly exists for computational reasons and to discard any possible large and otherwise significant structures if they are known in advance to not be interesting to a user. The algorithm depends most strongly on the neighbourhood non-member size $n_\text{noise}$, with low values producing more fine-grained clusterings that also have lower significances due to the lower sample size of the neighbouring point set. A value of 50-100 appears to be a good general value for many datasets, including \gaia{} data. Finally, useful $s_\text{min}$ values typically range from two (which will include some noise clusters) to five (which should be almost completely pure). In the next subsection, we demonstrate some more challenging examples of PANLEO in use.

\subsection{Tests on mock and real data}\label{sec:algorithm:tests}

\begin{figure}[t]
    \centering
    \includegraphics[width=\columnwidth]{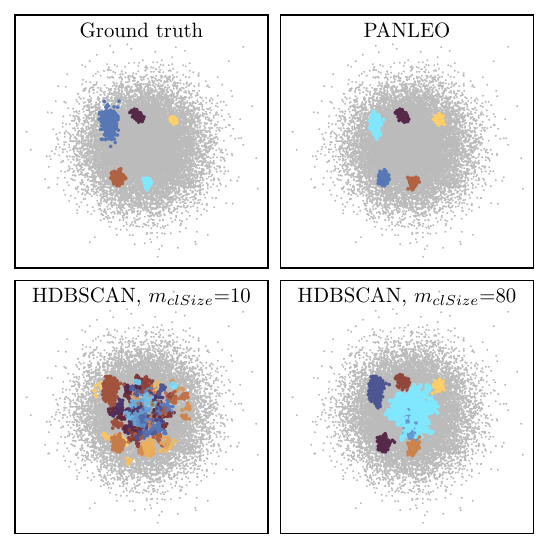}
    \caption{Example of applying PANLEO to a test dataset composed of 95\% noise points following a Gaussian distribution and five clusters. Cluster colours are arbitrary. The upper row shows the ground truth and PANLEO result with $s \geq 3$. The bottom row shows HDBSCAN with two $m_\text{clSize}$ values for comparison. \label{fig:panleo_gaussian_noise}}
\end{figure}

\begin{figure}[t]
    \centering
    \includegraphics[width=\columnwidth]{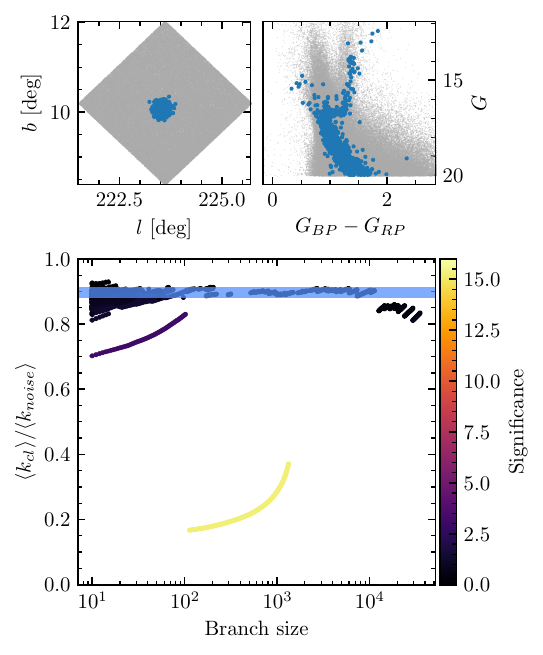}
    \caption{PANLEO applied to a small \emph{Gaia} DR4 region around Berkeley~39. \emph{Top row:} clustering result in position space and on a CMD. \emph{Bottom figure:} same as Fig.~\ref{fig:panleo_branch_mean} except for the clustering on this region of \emph{Gaia} data. Points are shaded by the final PANLEO cluster significance of each branch. The horizontal blue line indicates the adopted dendrogram ratio of this work for \emph{Gaia} data. \label{fig:panleo_b39_branches}}
\end{figure}

During the preparation of this work, we trialled PANLEO on a number of test and real datasets, including \gaia{} DR3 data for which a reasonably good clustering solution can be taken from \citetalias{HuntReffert_2023}. Although we leave a full discussion and treatment of PANLEO's accuracy for a future work, we show two examples in this section.

Firstly, in Figure~\ref{fig:panleo_gaussian_noise}, we show PANLEO applied to a challenging dataset containing a large number of Gaussian-distributed noise points, analogous to attempting to detect clusters in \gaia{} proper motions and parallaxes. The two lower panels show corresponding HDBSCAN leaf clustering solutions with two $m_\text{clSize}$ values. Due to the density peaking in the centre of the dataset, it is impossible for HDBSCAN to correctly label the centre as not being a cluster, even when $m_\text{clSize}$ is high. PANLEO is able to correctly recover all five clusters with zero false positives.

Secondly, we show PANLEO applied to a clustering field around the OC Berkeley~39 in Fig.~\ref{fig:panleo_b39_branches}. The upper panel shows the clustering result in this region \citepalias[a single cluster, in agreement with][]{HuntReffert_2023}, and the lower panel shows the evolution of the dendrogram branch ratio with respect to branch size. Aside from branches with a high branch size (that contain the cluster Berkeley~39, albeit immersed in noise), and a split of the cluster that is still slightly significant at branch sizes below 100, all other branches of the dendrogram in this region are insignificant and have a ratio compatible with the value calculated for uniform noise. PANLEO can hence assume that noise in noisy data is locally uniform for a sufficiently low $n_\text{noise}$, correctly recovering astrophysically relevant clusters with minimal user input. For the remainder of this work, we set $n_\text{noise}=50$, $m_\text{clSize}=10$, and $m_\text{samples}=10$, as these appear to be good general values for \gaia{} data.

\section{Cluster recovery}\label{sec:cluster-recovery}

In this section, we describe our \gaia{} DR4 cluster recovery pipeline in more detail. We discuss pipeline changes relative to \citetalias{HuntReffert_2023}, as well as how final cluster parameters were calculated.

\subsection{Choice of optimal data scaling}\label{sec:cluster-recovery:metric}

\begin{figure}[t]
    \centering
    \includegraphics[width=\columnwidth]{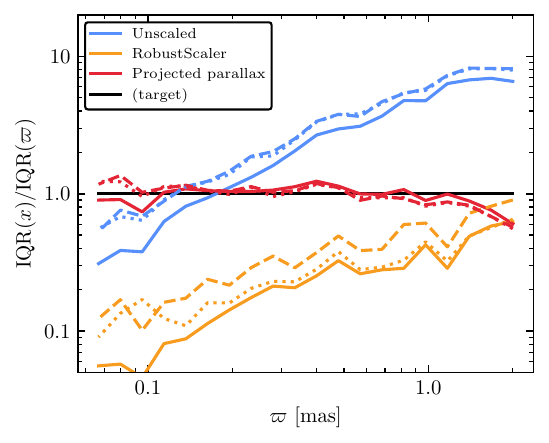}
    \caption{Ratio of interquartile range (IQR) in cluster member longitude (solid line), $\mu_{\alpha^*}$ (dashed line), and $\mu_{\delta}$ (dotted line) against IQR in $\varpi$ for clusters simulated between distances of 0.5 and 15~kpc. The blue, orange, and red sets of curves each show these ratios for unscaled cluster member data, cluster member data scaled with a \texttt{scikit-learn} \texttt{RobustScaler}, and for cluster members scaled by the projected parallax scaler introduced in this work. The black line shows the ideal case: all dimensions of cluster astrometry have the same scatter as cluster parallax. \label{fig:metric_scales}}
\end{figure}

\begin{figure}[t]
    \centering
    \includegraphics[width=\columnwidth]{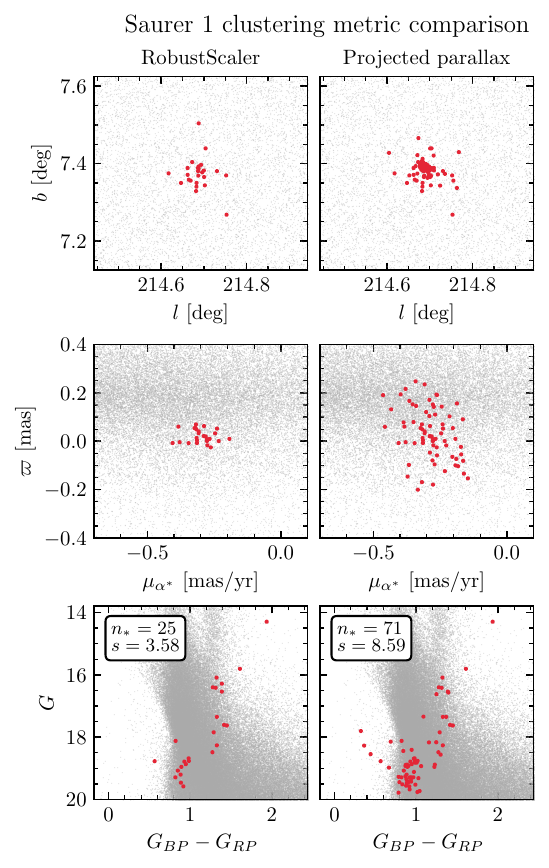}
    \caption{Example of attempting to detect the distant OC Saurer~1 with PANLEO using two different data metric strategies. The left and right columns show the \texttt{RobustScaler} from \citetalias{HuntReffert_2023} and the projected parallax introduced in this work, respectively. Each row of axes shows each detection in position, parallax vs proper motion, and colour-magnitude space, respectively. The text in the last row indicates the number of recovered stars $n_*$ and PANLEO cluster significance $s$. 
    \label{fig:metric_saurer_1}}
\end{figure}

A common issue in cluster detection in the \gaia{} era is that different axes of the dataset have different units and characteristic scales. It is not immediately obvious how to weight axes measured in degrees, in mas/yr, and in mas, all of which have heterogeneous error distributions, although some approaches are common in the literature.

The usual technique in clustering is to scale all dimensions of a dataset to have zero mean and unit variance \citep[e.g.][]{Castro-GinardJordi_2018}, potentially with additional scaling chosen by the authors based on some experiments or intuition \citep[e.g.][]{LiuPang_2019}. A related and slightly more outlier-resilient technique is to scale the data to have unit inter-quartile range (IQR) and zero median, as in \citetalias{HuntReffert_2023} using the \texttt{RobustScaler} of \texttt{scikit-learn}. In principle, these ideas are based on the idea of attempting to weight all dimensions of a dataset equally, assuming that all contain about the same amount of useful information, despite the fact that simple methodological choices (such as the size of the clustering field) will change the size of these scale factors.

In their study of clustering on Sco-Cen with the SigMA algorithm, \cite{RatzenbockGrossschedl_2023a} noted that as the characteristic size of star clusters in their position and proper motion spaces is distance-dependent, the optimal scale factor of the velocity and position data depends on the distance of the cluster. A cluster twice as far away will have half the dispersion on-sky and half the dispersion in proper motions, but likely still the same dispersion in parallax space, as the internal parallax dispersion of star clusters is always far smaller than the parallax error in \gaia{} data. They hence used distance-dependent velocity scale factors chosen on the velocities of neighbouring clusters in existing cluster catalogues, applying the SigMA algorithm multiple times with multiple different scale factors and eventually merging the results. \cite{RottensteinerRatzenbock_2026} extended \texttt{SigMA} to the Orion star-forming region (300–500 pc), where parallax errors stretch clusters along the line of sight. Their \texttt{DistantSigMA} pipeline clusters directly on $\alpha,\delta,\varpi,\mu_{\alpha^*},\mu_{\delta}$ and derives independent scale factors for each axis and each distance segment from simulated clusters convolved with \gaia{} uncertainties. The clustering approach of \cite{Castro-GinardJordi_2018,Castro-GinardJordi_2020,Castro-GinardJordi_2022} runs DBSCAN on datasets of varying spatial size but rescaled to unit variance and zero mean, which is effectively equivalent to trialling multiple different position scale factors.

Relatedly, multiple studies also perform clustering in Cartesian coordinates \citep[e.g.][]{kounkel_untangling_2019}, including recently by using a non-linear transform on distance to `compress' distances and transition to a more 4D-like Cartesian clustering at high distance \citep{OliverBuck_2026}. However, such approaches do not avoid the issue of data `compressing' at high distances, as the dispersion in tangential on-sky velocities will still decrease as distance increases. In addition, all purely Cartesian clusterings carry the disadvantage of distance uncertainties `polluting' all axes of the data (see also \citealt{RottensteinerRatzenbock_2026}).

Instead of re-scaling two axes of position and two axes of proper motion to remove their distance-dependent projection effects, polluting all five dimensions with distance uncertainties, a simple approach to this issue is to re-scale only the parallaxes of the dataset to have dispersions that match the typical dispersion of clusters in position and in proper motion. As proper motion and position dispersion in star clusters all decrease proportionally to parallax, this is as simple as performing clustering on $\alpha,\delta,\mu_{\alpha^*},\mu_{\delta},\varpi^2$. More specifically, we cluster on what we term `projected parallax', which is $\varpi \cdot |\varpi|$, ensuring that negative parallaxes remain negative even through this transform. A related but less formalised approach was taken by \cite{RottensteinerRatzenbock_2026}, who down-weighted only the parallax axis by constant factors in a preliminary clustering step, and then scaled all five astrometric axes separately for different segments of the clustering volume with factors derived from the preliminary clusters and the \gaia{} uncertainties at each cluster's position. Our transform instead removes the distance dependence directly, so that a single set of scale factors applies at all distances.

To calibrate our rescaling for the sizes of clusters, we simulated 100 Pleiades-like clusters in \gaia{} DR4 with realistic distance-dependent increases in extinction using \texttt{ocelot}\footnote{\url{https://github.com/emilyhunt/ocelot}} \citep{HuntReffert_2021}, and compared three scaling strategies: leaving the data unscaled; applying a \texttt{RobustScaler}, as in \citetalias{HuntReffert_2023}; or clustering on projected parallaxes, with the dispersion of clusters in proper motion and position linearly multiplied to have the same dispersion for this cluster. The interquartile range of proper motion and positional axes of the data relative to the dispersion in parallax is shown in Fig.~\ref{fig:metric_scales}. Applying a \texttt{RobustScaler} as in \citetalias{HuntReffert_2023} appears to be extremely sub-optimal at high distances, with parallaxes being weighted an order of magnitude more than proper motion and position, despite the fact that parallaxes are the least-certainly measured astrometric column of \gaia{} data. On the other hand, projected parallaxes with linear weights of 0.367 and 0.280, respectively, on positional and proper motion dimensions of the data produce a remarkably flat weighting of position, proper motion, and parallax data across over an order of magnitude in distance, only beginning to break down for nearby clusters where internal cluster parallax dispersion in \gaia{} DR4 begins to be measurable.

We show the dramatic improvement from clustering on projected parallaxes in Fig.~\ref{fig:metric_saurer_1} for the distant OC Saurer~1, which was missing from the cluster catalogue of \citetalias{HuntReffert_2023}. Applying PANLEO with the same scaling strategy as \citetalias{HuntReffert_2023} would now cause Saurer~1 to just about be blindly detected in \gaia{} DR4, with 25 member stars and a low significance of 3.58. On the other hand, projected parallax clustering blindly recovers almost three times as many member stars with around 2.5$\times$ the significance. The over-weighting of parallax when clustering on linear parallaxes is abundantly clear in the middle panels of Fig.~\ref{fig:metric_saurer_1}, which show how the \citetalias{HuntReffert_2023} strategy only recovers stars in a very narrow parallax range. In extensive tests, clustering on projected parallaxes is virtually always an improvement for clusters at distances ranging from a few hundred pc to over 10 kpc. We expect the incorporation of projected parallaxes to dramatically improve the detection and membership quality of distant star clusters in this work relative to \citetalias{HuntReffert_2023}.

\subsection{Clustering runs and parameters}\label{sec:cluster-recovery:fields}

In this section, we describe our clustering strategy and contrast it against the approach of \citetalias{HuntReffert_2023}. Owing partly to computational limitations of the implementation of HDBSCAN that they used, \citetalias{HuntReffert_2023} had to extensively tile the \gaia{} DR3 dataset to make running on the entire data feasible. They used a three-distance-region approach, first clustering on 12288 level 5 HEALPix pixels \citep{2005ApJ...622..759G} that included all eight level 5 pixels around them as overlap, then clustering on 192 level 2 pixels for stars with $\varpi>1$, and then finally running clustering on stars within 250~pc in a Cartesian coordinate system to allow for better detection of nearby clusters that have large projection effects on-sky. This approach resulted in a huge amount of cluster duplication between neighbouring fields, with thousands of duplications and merges needing to be solved largely by hand.

For this work, we aim to make the final merging process easier and take advantage of PANLEO's faster runtime by performing clustering on significantly larger fields. For our main clustering solution, we run clustering on 192 fields at HEALPix level 2, selecting all HEALPix level 3 pixels around each central pixel as overlap. The largest of these fields contains 163 million stars. Based on cluster sizes in \citetalias{HuntReffert_2024}, even in the worst-case scenario where a high-mass OC is on the edge of a central pixel, this run should always fully contain the Jacobi radius of OCs to around 250~pc. Within that distance, we supplement our results with a Cartesian clustering run on all stars with $\varpi>3.33$ (i.e. within 300~pc), which also has improved memberships for clusters dispersed on the sky including the Hyades. As the rescaling from Sect.~\ref{sec:cluster-recovery:metric} is not for Cartesian coordinates, we instead adopt a flat velocity scale factor of 10 for distances in pc and velocities in km/s, similar to the scale factors applied in \cite{RatzenbockGrossschedl_2023a} in Sco-Cen.

For clustering algorithm parameters, we use the PANLEO parameter defaults from Sect.~\ref{sec:algorithm:new-algorithm}, except for setting $m_\text{clSize,max}=250\,000$ for all clustering fields except for extremely crowded fields on the Galactic disk with more than 64 million stars, for which we use a lower and much faster to compute value of 100\,000. These values are high enough to capture all members of GCs. In addition, we set a very low minimum cluster significance of $s_\text{min}=1$, allowing us to make decisions at a later stage about what significance cut to use. As in \citetalias{HuntReffert_2023}, we ran clustering in a coordinate frame centred on the centre of the pixel to remove spherical distortions or discontinuities, with both positions and proper motions transformed to these frames.

Due to the current situation around large numbers of security vulnerabilities identified in vast swathes of software, extended downtime at Austrian supercomputer facilities forced some creative approaches to find a computing facility able to handle the full clustering run. As clustering is largely memory-limited, we modified a modest home PC with a spare SSD to create an additional 230 GB of swap memory. The full pipeline, mostly running one field at a time, took around 24 hours to run on this machine. Coupled with planned optimisations of the statistics code of PANLEO to a lower-level and easier to multi-thread language, we estimate that running the full pipeline on future similarly sized datasets but with access to proper scientific computing hardware would take on the order of $\sim${}3 hours or less.

\subsection{Merging of fields}\label{sec:cluster-recovery:merging}

After running PANLEO on the full \gaia{} dataset, the next step was to merge the different clustering fields as well as the distant and near clustering runs together. We follow an approach similar to \citetalias{HuntReffert_2023}.

\begin{figure}[t]
    \centering
    \includegraphics[width=\columnwidth]{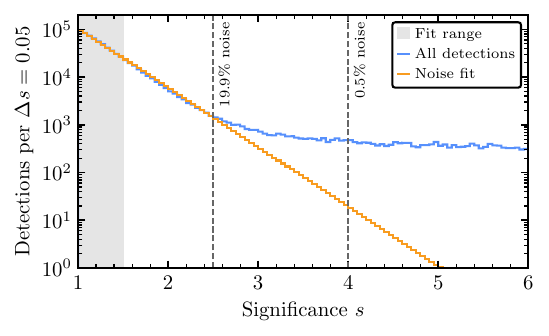}
    \caption{Significances of all PANLEO detections of the distant run before the merging process, in bins of ${\Delta s=0.05}$. The orange fit represents an exponential noise model ${N(s)=A\exp (- (s-1)/\tau)}$, fitted on the grey shaded range ${1 \leq s < 1.5}$, where almost all detections appear compatible with noise, and extrapolated to higher significances. The dashed lines show the catalogue cut at $s=2.5$ and a high-quality cut at $s=4$, labelled by the expected noise fraction above each cut.}
    \label{fig:significance_cut}
\end{figure}

Firstly, we decided to drop clusters with significances below 2.5. Based on the fits shown in Fig.~\ref{fig:significance_cut}, we adopted this cut as almost all clusters below this point appear compatible with noise. This filtering significantly eases the process of merging clusters together.

Next, we calculated the mean position and parallax of clusters. We drop all clusters with $\varpi>10$ from the distant run, and drop all clusters with $\varpi<4$ from the nearby run. Next, we automatically kept all clusters from the distant HEALPix level 2 run with a mean position inside the central level 2 pixel of each clustering field. To account for the fact that some clusters on the edge of the distant run fields could get unlucky by random chance and have a mean cluster centre outside of the central pixel in all fields they appear in, we also retain clusters from the boundary region if their centre is no more than $\min(\max(1, 2\cdot\varpi), 6)$ degrees away from the central cluster pixel. After extensive tests, we found that this parallax-dependent threshold had effectively no chance of dropping clusters accidentally. We removed three clusters by hand that appear to simply be clusterings of entire fields at high $b$, likely due to $m_\text{clSize,max}$ being set too high for these significantly emptier regions.

Finally, we merged all different fields with a multi-step process. We first calculated the Jaccard similarity of all candidate cluster membership lists, which is given for sets of cluster members $A$ and $B$ by
\begin{equation}\label{eq:Jaccard-sim}
    J(A,B) = \frac{|A \cap B |}{|A \cup B|},
\end{equation}
\noindent
where $|X|$ denotes the number of members in a given cluster $X$. Equation~(\ref{eq:Jaccard-sim}) directly measures the similarity between two sets with a score between zero and one. We also calculated the `minor' Jaccard similarity, which measures the size of the intersection relative to the smaller of the two clusters as
\begin{equation}\label{eq:Jaccard-minor}
    J_m(A,B) = \frac{|A \cap B |}{\min(|A|,|B|)},
\end{equation}
\noindent
which is useful as a measure of whether a cluster is likely to be a subset or superset of another. We calculated $J$ and $J_m$ for all possible cluster matches in the catalogue, and applied a range of strategies to these matches to solve for a single, deduplicated catalogue:

\begin{enumerate}
    \item Drop all matches with $J_m<0.1$ as being too minor to consider.
    \item Construct connected components graphs for all groups of matches, with edge weights of $J$ and $J_m$.
    \item For each graph, starting with the cluster with the highest $s$, tag all matches with $J\geq0.9$ as being in the same cluster and discard the cluster with lower $s$. Use a lower threshold of $J\geq0.8$ for graphs containing only two nodes. When discarding clusters, the accepted cluster retains all matches of the discarded one.
    \item For all matches with $J_m\geq0.9$, follow the previous step, except by accepting the cluster with the most stars.
    \item Starting with the cluster with the highest $s$, accept any remaining matches with $J_m\geq0.5$ as being a subset or superset of the same cluster, and create new merged clusters that merge multiple results from multiple runs.
\end{enumerate}

After multiple trials of various different approaches and checks for missed clusters, this strategy was found to produce the highest-quality output catalogue. Around 30 cases could not be solved with this strategy, as they retained edges with $0.1\leq J_m<0.5$; these cases were checked by hand, usually by proposing to merge the cases together.

\subsection{Splitting of binary clusters}\label{sec:cluster-recovery:splitting}

Density-based clustering algorithms struggle to separate overlapping clusters, which is the case for some binary OCs in \gaia{} data such as Collinder~394 and NGC~6716 \citepalias{HuntReffert_2023}. We looked for plausible cases where this had occurred and identified \TotalSplitClusters{} such binary clusters to split. Then, we followed \citetalias{HuntReffert_2023} and split these clusters with Gaussian mixture models with two (or occasionally three) components. In all cases except for the Collinder~394 and NGC~6716 pair, we split these clusters using 5D astrometry; for that pair, we used only 2D positions, as the clusters have effectively identical proper motions and parallaxes.

Having split binary clusters, we are left with a catalogue of \TotalClusters{} for further analysis. We calculate their parameters following the methods described in Appendix~\ref{app:parameters} and then proceed to cross-match the catalogue against the literature.

\section{Crossmatching}\label{sec:xmatch}

To validate our results and define names for already known objects, we crossmatched the 12\,495 final CCATS clusters against various state-of-the-art cluster and local volume object catalogues. To identify Galactic OCs and GCs, we compared our results to the progenitor catalogue of \citetalias{HuntReffert_2024}, the Galactic globular cluster catalogue of \citet[][\citetalias{VasilievBaumgardt_2021}]{VasilievBaumgardt_2021}, the unified cluster catalogue \citep[][\citetalias{PerrenPera_2023}]{PerrenPera_2023}, as well as to the recent cluster catalogues \citet[][\citetalias{He_2026}]{He_2026}  and \citet[][\citetalias{OliverBuck_2026}, v2]{OliverBuck_2026}, which are not yet included in the \citetalias{PerrenPera_2023}. We also considered the reported new clusters of \citet[][\citetalias{GaiaCollaborationCastro-Ginard_2026}]{GaiaCollaborationCastro-Ginard_2026} in the crossmatch. We further cross-matched to the \texttt{SigMA}-algorithm solutions for the Scorpius-Centaurus OB association \citep[][\citetalias{RatzenbockGrossschedl_2023a}]{RatzenbockGrossschedl_2023a} and the Orion OB association and its surroundings \citep[][\citetalias{RottensteinerRatzenbock_2026}]{RottensteinerRatzenbock_2026}, which are sensitive to the mostly unbound substructures of these regions. Lastly, we matched identified clusters to extragalactic objects using the Milky clouds\footnote{Historically termed the Magellanic Clouds, we follow \cite{reyes_astronomers_2023} and refer to them with more modern terminology as the Milky Clouds.} (LMC and SMC) cluster and association catalogue of \citet[][\citetalias{Bica_2008}]{Bica_2008} and the Local Volume Database \citep[][\citetalias{Pace_2025}]{Pace_2025}, which, beyond many Milky Way globular clusters, also compiles dwarf galaxies and extragalactic star clusters.

Columns 1--3 in Table~\ref{tab:crossmatch_catalogues} list the catalogues along with the applied data cuts, from which we obtained a well-constrained member sample with as few duplicated literature objects as possible. The number of clusters remaining in each crossmatch catalogue after the cuts is given as $n_c$. The table entries are ordered by naming priority, according to the reliability and availability of object types in the catalogue: If a CCATS cluster was matched to the same literature object listed in several catalogues, the final name was taken from the catalogue with the highest priority among the entries that passed either crossmatch (Sect.~\ref{sec:xmatch-combination}).
  \begin{table*}
  \caption{Literature catalogues used for crossmatching, in order of naming priority, along with data cuts and recovery rates.}
  \centering
  \label{tab:crossmatch_catalogues}
  \begin{tabular}{l  l r r  r r r}
  \hline\hline
  Catalogue identifier  & Data cuts & $n_c$ & J & S & $n_{\rm matched}$ (\%) & $n_{\rm name}$ \\
  \hline
  \citetalias{VasilievBaumgardt_2021}                      & $p \geq 0.5$ & 170 &  151 &  155 &  155 (91) &  155 \\
  \citetalias{RatzenbockGrossschedl_2023a}                     & -- &  37 &   30 &   22 &   31 (84) &   13 \\
  \citetalias{RottensteinerRatzenbock_2026}                      & no robust outliers, $p \geq 0.5$&100 &   62 &   51 &   65 (65) &   42 \\
  \citetalias{Bica_2008}                                   & -- &  3\,739 &   -- &  234 &  234 (6)  &  213 \\
  \citetalias{Pace_2025}                                       & -- & 1\,826 &   -- &  306 &  306 (17) &   68 \\
  \citetalias{HuntReffert_2024}                                & $p \geq 0.2$, no clustering error note  & 7\,165 & 5\,436 & 5\,538 & 5\,815 (81) & 5\,126 \\
  \citetalias{PerrenPera_2023}                                  & $P_\mathrm{dup} < 0.8$, $p \geq 0.5$ &  16\,366 & 7\,474 & 7\,800 & 8\,014 (49) & 1\,920 \\
  \citetalias{He_2026}                                          & -- & 486 &  296 &  367 &  367 (76) &  354 \\
\citetalias{GaiaCollaborationCastro-Ginard_2026}        & $p_1 > 0.5$, not in \citetalias{HuntReffert_2024} &  50 &   50 &   50 &   50 (100)&   10 \\
\citetalias{OliverBuck_2026}                     & unknown\tablefootmark{a}, $N_* < 1000$ & 1\,397 &  149 &  166 &  189 (14) &  140 \\
  \hline
  \end{tabular}
  \tablefoot{$n_c$ denotes the number of catalogue clusters after the cuts, the columns J and S list the number of clusters that were matched to at least one CCATS cluster in the similarity-based (J) or the spatial (S) crossmatch. The total number (and fraction) of clusters that passed at least one of the two crossmatches is listed in $n_{\rm matched}$, and $n_{\rm name}$ lists the number of CCATS clusters named after an entry of a given catalogue.
  \tablefoottext{a}{Only clusters labelled ``Unknown'' in all of their crossmatches with \citetalias{HuntReffert_2024}, \citetalias{PerrenPera_2023},
  \citetalias{VasilievBaumgardt_2021}, \citet{Battaglia_2022}, and \citet{Mateu_2023}.}
  }
  \end{table*}

\subsection{Crossmatch strategy}\label{sec:xmatch:strategy}

We first converted the \texttt{dr3\_neighbourhood} table in \gaia{} DR4 into a best neighbour DR3/DR4 crossmatch table, aiming to establish unique one-to-one correspondences between both data releases. This best neighbour table allows for clean, straightforward crossmatches to cluster catalogues based on \gaia{} DR3, but without the ambiguities present in the original neighbourhood table. Most stars had either unique matches or only one match from a set of candidates that flagged \texttt{probable\_match=True} in the neighbourhood table. However, in some cases, several probable matches are reported, for instance, for \gaia{} DR3 sources that have been separated into several components in \gaia{} DR4. In such cases, the least separated and brightest component inherited the unseparated system identifier, and we left its other components without a DR3 identifier to avoid generating duplicates. For more complex networks of DR3/DR4 matches, we selected the best matches available between all entries. This ensured that no duplicated DR4 or DR3 source identifiers entered our final best neighbour table. Some DR4 sources remained without a reasonable and unique DR3 source ID, but the more relevant DR3 sources were matched to DR4 counterparts in almost all cases.

Next, we performed two independent literature crossmatches: a membership-based similarity matching (Sect.~\ref{sec:xmatch-similarity}) and a spatial on-sky crossmatch, aided by parallax and proper motion information where available  
(Sect.~\ref{sec:xmatch-spatial}). The results were then combined to obtain a final name for each matched CCATS cluster (Sect.~\ref{sec:xmatch-combination}). The similarity-based crossmatch was only performed for catalogues with published member lists, whereas the spatial crossmatch was performed for all catalogues listed in Table~\ref{tab:crossmatch_catalogues}. All crossmatches were performed using CCATS cluster members with $p\geq 0.5$. 

A well-known difficulty of performing literature crossmatches is the fact that the same object can be listed in various catalogues under different aliases, resulting in a misleading number of crossmatch hits for a given CCATS cluster. To alleviate this problem, we grouped individual literature entries into unique objects if they share the same name\footnote{After manually standardising spellings such as Rup/Ruprecht, vdBH/BH, etc., and adding two aliases missing from the \citetalias{PerrenPera_2023} (IC~1276 =
  Palomar~7, Pismis~26 = Ton~2).} or are listed in the alias-column of the \citetalias{PerrenPera_2023} catalogue, preserving all aliases and their catalogue provenance. Individual crossmatch links were then only counted between CCATS clusters and unique literature objects. They were sorted into four categories:
\begin{itemize}
    \item 1:1: exactly one CCATS cluster and one unique literature object are linked.
    \item 1:many: one CCATS cluster is linked to $\geq 2$ literature objects.
    \item Many:1: one literature object links $\geq 2$ CCATS clusters.
    \item Many:many: $\geq 2$ CCATS clusters are linked to $\geq 2$ literature objects.
\end{itemize}

\subsubsection{Similarity-based matching}
\label{sec:xmatch-similarity}

We crossmatched all catalogues with published membership lists to the CCATS clusters, using \emph{Gaia} DR4 source identifiers for the cluster catalogue of \citetalias{GaiaCollaborationCastro-Ginard_2026}, and DR3 source identifiers for all others. For each crossmatched pair of a literature cluster and a CCATS cluster, we calculated $J$ and $J_m$ following Eqns.~\ref{eq:Jaccard-sim} and \ref{eq:Jaccard-minor}, and retained all links with 
\begin{align*}
    N_{\rm overlap, *} &\geq 5\\
    J &\geq 0.5~\text{or}~J_m \geq 0.5 .
\end{align*}
In total, 7\,401 CCATS clusters (59.2 \%) were linked to 8\,611 unique literature objects. Among the links, 6\,124 were characterised as 1:1 links (2\,586 with $J\geq0.5$), 1035 were 1:many links, 98 were many:1 links, and 144 were many:many links.

Each 1:1 link was assigned to its literature object, and the best match $J$ value and provenance catalogue were stored. For 1:many links, the winning link was chosen according to the highest similarity for $J \geq 0.5$ (458 clusters), and otherwise based on the highest number of shared members between a literature and a CCATS cluster (577 clusters). 
In the many:1 case, the CCATS cluster with the highest $J$ value was assigned the literature object name, while the other CCATS clusters were denoted as its `splinters' and numbered in decreasing order of $J$. 
These splinter cases often correspond to cluster tidal tails that were detected as a single coherent structure in previous works but that are now split in this work.
Lastly, the many:many case names were decided by greedy name assignment, meaning that we first ranked all matches ($J \geq 0.5$) by decreasing $J$, and then the remaining links by decreasing number of shared stars. Literature names were then assigned to the CCATS cluster with the highest similarity, provided that no other cluster had already been assigned the same name. CCATS clusters left without a corresponding literature object after the assignment were labelled as splinters of their best-linked literature object.


\subsubsection{Spatial matching}
\label{sec:xmatch-spatial}

In the spatial crossmatch, we compared the positions and mean astrometry of each CCATS cluster with those of literature clusters. For the catalogues with available membership lists, we computed the cluster centres, half-member radius $r_{50}$ and the means and dispersions of parallax and proper motions. For \citetalias{Bica_2008} we used the object positions from their catalogue and set $r_{50}$ to half their published minor axis, and for \citetalias{Pace_2025} we used the published position, half-light radius, proper motions and their uncertainties, where available, and their distances, converted to parallax.

To count as a spatial crossmatch, a pair of clusters had to agree in position and astrometry as follows:
 \begin{align}\label{eq:position-crit}
    &\theta \leq 2\, \min\left(r_{50},\, r_{50,\rm lit}\right) \\
    &|\Delta x| \leq 2\sigma_x \quad \text{for } x = \mu_{\alpha*},\, \mu_\delta,\, \varpi. \label{eq:astrom-crit}
  \end{align}
Here, $\theta$ denotes the angular separation of the two cluster centres and $\sigma_x = \sqrt{\sigma_{x,\rm CCATS}^2 + \sigma_{x,\rm lit}^2}$ combines the spreads of $x$ in both clusters. For \citetalias{Pace_2025}, we used the catalogue uncertainties instead of the spread. The minimum criterion of Eqn.~\ref{eq:position-crit} ensures that the clusters truly coincide instead of one cluster merely overlapping with the other. Each spatially determined link received a score
\begin{align}\label{eq:xmatch-score}
S = \frac{1}{2}\left[\left(1 - \frac{\theta}{2\, r}\right) + \left(1 - \max_x \frac{|\Delta x|}{2\, \sigma_x}\right)\right],
\end{align}
where $r$ is the radius used in Eqn.~\ref{eq:position-crit}. The score is a continuously assigned value $S \in [0,1]$, where 1 means identical centres and astrometry and 0 denotes pairs that only just pass the spatial match separation criteria above.

However, the minimum condition in Eqn.~\ref{eq:position-crit} can result in a rejection of genuine crossmatches, if one catalogue recovers only the compact core of an object and the other includes a more extended member sample. For those cases, their centres can differ by more than twice the core radius. We therefore used a minimum radius $r_{\rm floor} = 0.05^\circ$ in Eqn.~\ref{eq:position-crit}, whose value was empirically calibrated on the member overlaps of Sect.~\ref{sec:xmatch-similarity}. This floor mainly affects objects beyond $\sim$2.6~kpc, where it corresponds to a minimum separation limit of 4.5~pc (17.5~pc at 10~kpc). With the floor, 50 additional CCATS clusters received a literature name, and 63 names from the similarity-based crossmatch were confirmed by the spatial crossmatch (see Sect.~\ref{sec:xmatch-combination}).

We did not apply the floor to the \citetalias{Bica_2008} catalogue of the Milky clouds. As it contains no astrometric columns, it can only be matched to CCATS clusters on 2D sky position, and we found that in this case, enforcing $r_{\rm floor}$ only artificially inflates the number of links between CCATS clusters and literature objects without yielding improved cluster recovery. To avoid mismatching nearby clusters to the \citetalias{Bica_2008} catalogue, we also compared it only with CCATS clusters with $\varpi \leq 0.2$\,mas. 

We also did not apply the floor to the \citetalias{OliverBuck_2026} catalogue, but for a different reason. Their `Unknown' cluster subset was not validated against \citetalias{Bica_2008}, \citetalias{Pace_2025}, or \citetalias{He_2026}, so allowing $r_{\rm floor}$ for those clusters would have replaced matches to ten established objects, including eight LMC and SMC clusters. 

Lastly, we implemented two exceptions for the \citetalias{Pace_2025} catalogue. First, some of its objects lack astrometric values or radii, which sometimes led to mismatches with objects at the wrong distances. To avoid those, we set missing proper motions for objects beyond 300\,kpc to $\mu = 0$, together with an assumed uncertainty on the transverse velocity of $400$\,km\,s$^{-1}$, $\sigma_\mu = 400\,{\rm km\,s^{-1}} / (4.74\, d)$. This prevented two mismatches with galaxies at more than 4~Mpc behind the Galactic plane (HIZOA~J1149-62 and HIZSS-021). Objects with $d<300$~kpc without a proper motion were instead compared in parallax only, and objects without a half-light radius were matched with $r_{\rm floor}$. Together, these two rules allowed us to name nine CCATS clusters after \citetalias{Pace_2025} objects (five previously unnamed, four previously named after open clusters), and seven of them extragalactic (such as M~31, M~33, and NGC~2403). Second, we found that the centres of distant \citetalias{Pace_2025} objects can be less certain than Eqn.~\ref{eq:position-crit} assumes. Therefore, we expanded the match radius for \citetalias{Pace_2025} objects with $d>20$~kpc with a measured proper motion, and excluded globular clusters of dwarf galaxies, to a factor of 4 instead of 2 in Eqn.~\ref{eq:position-crit}. With this exception, we matched two more extragalactic objects  (Horologium~I and Whiting~1). 

These exceptions were added after careful manual consideration to ensure as high a correct match rate as possible against extragalactic contamination, ensuring that CCATS objects have the best possible names that we were able to give them.


As in the similarity-based crossmatch, the spatial links were grouped into unique literature objects, which we then sorted into the four categories described in Sect.~\ref{sec:xmatch:strategy}. Each category was resolved based on the highest-scoring $S$ instead of $J$ and the number of shared stars between clusters. The spatial crossmatch yielded no additional subset/extended qualifiers.

\subsubsection{Combination}
\label{sec:xmatch-combination}

We compared the results of the similarity-based and spatial crossmatch for each CCATS cluster, grouping by literature object again. Of the 8\,059 clusters with at least one link, 7\,279 have crossmatches in both the similarity- and the spatial method, 122 clusters were found only in the similarity-based crossmatch and 658 only in the spatial crossmatch. For the 780 objects with only either a spatial or a similarity-based crossmatch, the final name assignment was straightforward. For the clusters with crossmatches in both methods, both methods pointed to the same literature object in 95\% of the cases (6\,919 clusters). In the remaining 360 cases, the two methods proposed different literature objects as best crossmatch results, but in 348 cases, the object chosen by one method was also among the other's candidate links. In those cases, the similarity-based result was given preference, as we find shared members provide more direct evidence than coinciding positions and astrometry. We made an exception for objects of \citetalias{Bica_2008} and \citetalias{Pace_2025}, which have no member lists and thus cannot be considered in the similarity-based crossmatch, deciding in favour of links to these catalogues for all 15 clusters with ambiguous results, and for six of the 12 clusters where the two methods linked entirely different objects. The remaining six conflicts were resolved in favour of the older of the two literature references. 
Splinters found only by the spatial crossmatch were treated as new clusters, since only their position and motion, but no shared members, connect them to any literature object.

After resolving the conflicts, each cluster received the name of the highest-priority catalogue among all entries of its literature object that passed either crossmatch. Splinters received the name of the main piece of their object, followed by `-splinter-\#'. If two CCATS clusters received the same name, the one sharing more members with the literature object kept it, while the other either became a splinter (similarity-based name) or a new cluster (spatial name). 

\subsubsection{Extragalactic clusters, halo streams and contaminants}

To flag potential extragalactic sources among our member stars, we cross-matched them against extragalactic reference sets. For the Milky Clouds (LMC and SMC), M31, and M33, we adopted the \citet{Gaia_MCs_M31_M33} base sample and applied their recommended probability cut to conservatively suppress Milky Way foreground contamination, before matching directly on DR4 identifiers against all cluster member stars. In addition, we crossmatched our member stars against the Alma Luminous Star (ALS) catalogue IV \citep{ALS_4} to identify known massive stars in the LMC and SMC; because ALS IV is indexed on DR3 source identifiers, we first translated them to DR4 source identifiers via our DR3/DR4 best neighbour crossmatch table.

We also checked our clusters for groups of quasars using the Gaia DR4 Discrete Source Classifier (DSC), using the mean value over all cluster members. This parameter follows an approximately bimodal distribution for the CCATS clusters, with most clusters having a mean close to zero, and a second, smaller group above 0.75. We found 149 clusters where more than half of the members look like quasars, all with a mean proper motion of $\mu \lesssim 0.16$~mas\,yr$^{-1}$ and parallaxes consistent with zero. 143 objects have no literature crossmatch, three correspond to \citetalias{OliverBuck_2026} clusters and another three were crossmatched to extragalactic sources from the \citet{Pace_2025}. We mark these objects as having type \texttt{q} in the final catalogue and include the column \texttt{mean\_classprob\_dsc\_combmod\_quasar}, which records the mean \gaia{} DR4 quasar probability for each cluster. 

Following the cluster catalogue crossmatch, we matched the catalogue against the \texttt{galstreams} library of roughly 140 Galactic stellar streams \citep[][v1.2.1]{Mateu_2023}. First, clusters with centres (defined as the mean position of all cluster members) within 1$^\circ$ of a stream track were selected and compared based on their position, proper motions and distances to the stream track (where provided by \texttt{galstreams}). After merging streams that were initially recovered as separate clusters, we recover matches to 28 streams in total.
All matches are shown in Fig.~\ref{fig:stellar_streams_comp}.
This is a first, conservative crossmatch with known stellar streams to highlight the recovery of these objects and ensure that they are not assigned new names. A more detailed analysis and catalogue of stream candidates will be the focus of a follow-up paper.

Finally, we applied object classifications to our crossmatches, following the method in Appendix~\ref{app:preliminary-types}.

\subsection{Crossmatch results}\label{sec:xmatch:results}

In total, 8\,069 of the \TotalClusters{} CCATS clusters (65\%) received a literature name, including 62 splinters of 60 literature objects. Another 143 clusters were labelled as QSO groups, which leaves 4\,283 new cluster candidates (34\%), including 17 splinters found only by the spatial crossmatch.

Columns 4--7 of Table~\ref{tab:crossmatch_catalogues} list the number of literature clusters recovered in each step and in total, for each catalogue, along with the number of final names derived from the respective catalogue. In general, both crossmatch approaches find a very similar number of literature clusters, and the general match rate is high for almost all catalogues. We note that the $n_{\rm match}$ number does not always agree with the number of names assigned from a given catalogue $n_{\rm name}$ due to the priority ordering of the names and our grouping of the crossmatch links by unique literature objects. We recover most entries of the catalogues based \emph{Gaia} data: the fraction of $n_{\rm match}$ is 91\% of the \citetalias{VasilievBaumgardt_2021} globular clusters, 84\% for \citetalias{RatzenbockGrossschedl_2023a}, 81\% for \citetalias{HuntReffert_2024}, 76\% for \citetalias{He_2026}, and 100\% for the 50 \citetalias{GaiaCollaborationCastro-Ginard_2026} clusters. 

Within a catalogue, the reported crossmatch rate often reflects the reliability of the entries. For instance, it corresponds to 93\% for the high-quality \citetalias{HuntReffert_2024} clusters (CST $\geq 5$ and CMD class $\geq 0.5$), and drops from 85\% for cluster class 1 to 54\% for class 3 of \citetalias{He_2026}. For \citetalias{PerrenPera_2023}, we recover 85\% of the class A entries, but only 17\% of class D. 

The significantly lower recovery rate of the LMC and SMC catalogue objects \citepalias[][]{Bica_2008,Pace_2025} is expected, given that the goal of this work is to improve the census of Galactic stellar systems and that \gaia{} does not have as much photometric depth as dedicated LMC and SMC surveys. Therefore, reaching even 6 and 17\% recovery rates of predominantly extragalactic catalogues is an unexpected benefit of the clustering. As a comparison, the \citet{HuntReffert_2023} catalogue only achieved a crossmatch rate of 0.6\% with the \citetalias{Bica_2008} catalogue. The \citetalias{OliverBuck_2026} subset, of which we recover 14\%, contains only clusters without a counterpart in earlier catalogues.

\section{Results}\label{sec:results}

\begin{table}
  \caption{Overview of the CCATS content by object type.}
  \centering
  \label{tab:catalogue_overview}
  \begin{tabular}{l l c c c}
  \hline\hline
  System & Object type & Type & Total & $s>4$ \\
  \hline
  Milky Way & OCs              & \texttt{o} & 10\,642 & 6\,616 \\
  & GCs          & \texttt{g} & 167 & 163 \\
  & Associations               & \texttt{a} & 1\,100 & 269 \\
  & Stellar streams            & \texttt{s} & 28 & 10 \\
  \hline
  SMC / LMC & OCs              & \texttt{o} & 276 & 76 \\
  & GCs          & \texttt{g} & 74 & 34 \\
  & Associations               & \texttt{a} & 6 & 0 \\
  \hline
  Sagittarius & GCs          & \texttt{g} & 7 & 7 \\
  \hline
  Other & MW dwarfs          & \texttt{d} & 25 & 21 \\
  & Extragalactic              & \texttt{e} & 21 & 14 \\
  & Quasar group               & \texttt{q} & 149 & 2 \\
  \hline
  Full catalogue             & OCs & \texttt{o}         & 10\,918 & 6\,692 \\
   & GCs & \texttt{g}         & 248 & 204 \\
   & All (no quasars) & --         & 12\,346 & 7\,210 \\
   & All & --         & 12\,495 & 7\,212 \\
  \hline
  \end{tabular}
\end{table}

Our final catalogue contains a total of 12\,495 entries, 7\,212 of which are in a higher-quality subset with $s>4$. Table~\ref{tab:catalogue_overview} shows summary statistics for different object types and host galaxies. One stand-out statistic is the total of 248 GCs across four different galaxies. Our catalogue offers a ready-to-go solution for analysis of GCs in the Milky Way group. While detecting LMC, SMC, and Sagittarius GCs was not an original goal of this work, many have such high-quality memberships that including them here will benefit the astronomical community.

In Fig.~\ref{fig:allsky}, we plot the on-sky distribution of the CCATS objects, showing only members with $p\geq0.5$, coloured by distance. In addition to the thousands of open clusters in the Galactic disk, the figure
shows stellar streams and clusters with tidal tails at high Galactic latitudes, distant
globular clusters, and the more than 300 objects in the LMC and SMC. The nearby Scorpius--Centaurus and Orion OB associations are also clearly visible.


\begin{figure}
    \centering
    \includegraphics[width=\linewidth]{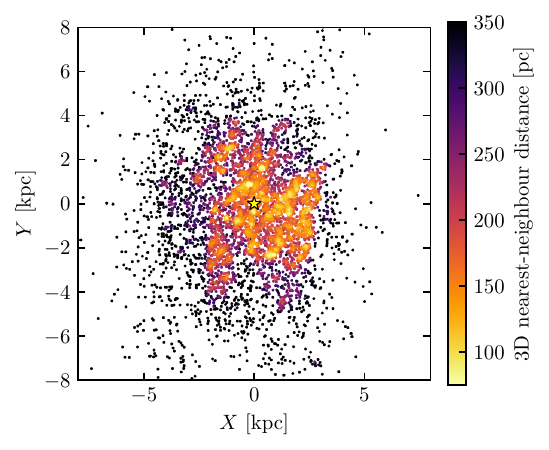}
    \caption{Galactic ($X,Y$) top-down view of all CCATS open clusters (type \texttt{o}) with a significance $s\geq 3.5$, colour-coded by their distance to their 30$^{\rm th}$ nearest neighbour. An interactive 3D version is available at \href{https://ccats.io/explore}{ccats.io/explore}}.
    \label{fig:face_on_NN}
\end{figure}

Figure~\ref{fig:face_on_NN} shows a top-down view of the distribution of CCATS objects ($s\geq 3.5$) classified as open clusters in Galactic Cartesian coordinates. The clusters are shaded according to their 3D distance to their 30$^{\rm th}$ nearest neighbours, and appear to be tracing Milky Way spiral structure, even without any additional cuts on age.

\begin{figure}
    \centering
    \includegraphics[width=\linewidth]{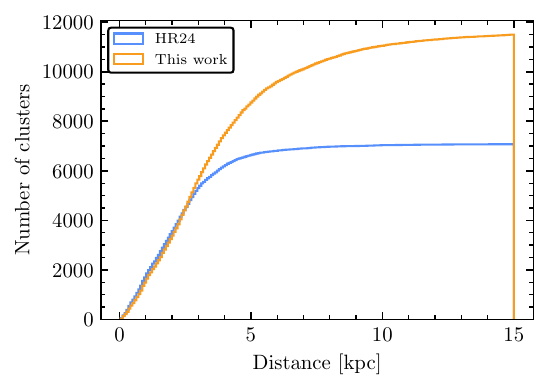}
    \caption{Cumulative count of objects labelled as an OC or association in this work vs. OCs and assocations in \citetalias{HuntReffert_2024}, as a function of distance. Both samples only show clusters in the Milky Way's disk.}
    \label{fig:face_on_new_cluster}
\end{figure}

The improvements to distant cluster detection are obviously visible for OCs and associations in Fig.~\ref{fig:face_on_new_cluster}. Whereas \citetalias{HuntReffert_2024}'s cluster distribution appeared to flatten off relatively relatively sharply around 3~kpc, reflecting that this was roughly their completeness limit even for the highest-mass clusters \citepalias{HuntReffert_2024}, CCATS leverages \gaia{} DR4 to extend the high-distance tail of known OCs to significantly higher distances. Notably, \citetalias{HuntReffert_2024} has almost no OCs beyond 6-7~kpc, yet this is a range in which we still report over 1000 additional OCs.

\section{Recommendations for use of this catalogue}\label{sec:recommended-use}

\subsection{Suggested quality cuts}

Firstly, we strongly recommend applying quality cuts based on cluster significance $s$ that depend on the specific science case, as in \citetalias{HuntReffert_2023}, who recommended cutting based on their CST. In general, PANLEO cluster significances are more conservative than the CST, and lower values in this work correspond to clusters with similar quality as in \citetalias{HuntReffert_2023}.

When completeness is desired over absolute purity, the minimum value of $s=2.5$ will push completeness as much as appears possible with this dataset and produce a catalogue of \TotalClusters{} clusters, albeit at the cost of some false positives being included (Fig.~\ref{fig:significance_cut}). From our noise fit, we expect $19.9\%$ of detections with $s \geq 2.5$ to be noise. This is likely an overestimate, since the fit assumes that all detections with $1 \leq s < 1.5$ are noise, and fitting the noise together with a simple model for the remaining detections gives a lower value of 12--16\%. Fully modelling the false positive and false negative rates is beyond the scope of this work. We recommend $s>4$ as a general, high-quality cut, which includes only a very small number of false positives (Fig.~\ref{fig:significance_cut}) while producing a sample of \TotalClustersHighQL{} clusters. Even higher $s$ values can be selected when samples of clusters with particularly high separation from their surrounding field are desired.

Next, users should bear in mind that this catalogue includes not just clusters in the Milky Way, but also in the LMC, in the SMC, dwarf galaxies orbiting the Milky Way, stellar streams, and external galaxies. Filtering on cluster type (see Appendix~\ref{app:preliminary-types}) is hence necessary, in addition to removing or selecting LMC and SMC clusters with the provided flag in the table where required. Selecting cluster types \texttt{o}, \texttt{a}, and \texttt{g}, as well as selecting only clusters with \texttt{galactic=True} will recover a sample of only clusters orbiting the Milky Way directly. Dwarf galaxies around the Milky Way can be recovered with tag \texttt{d}. The preliminary sample of halo streams in this catalogue has type tag \texttt{s}, while all extragalactic content not in the Milky Way system has tag \texttt{e} or \texttt{q}. We leave all traces of clustering in \gaia{} DR4 in our catalogue regardless of cluster type, as all clusters will have a use for different cases.

The current catalogue is only our first iteration in \gaia{} DR4, and we plan to continually extend CCATS with more parameters, quality classifications, improved object types, comparisons against other datasets, and more. One omission is that the current catalogue does not include colour-magnitude diagram classifications as in \citetalias{HuntReffert_2023}; classifications based on the colour-magnitude diagram in \gaia{} colours alone often exclude very young or old clusters erroneously, as \cite{QuintanaHunt_2025} reported for the \citetalias{HuntReffert_2023} catalogue's classifications. We are developing an improved method over past literature approaches and leave the colour-magnitude diagram to a future work. In our assessment, most clusters with $s>4$ show a good-quality colour-magnitude diagram, or correspond to known young or heavily reddened clusters where colour-magnitude diagram scatter is to be expected in the optical due to strong differential reddening.

To aid in the use of the catalogue, we will maintain a website at \url{https://ccats.io} that includes a cluster search, a blog with news and updates on the CCATS project, and interactive figures for exploring the catalogue\footnote{We note that a similar utility exists for the UCC (\url{https://ucc.ar}), which serves as an excellent querying tool for users interested in conducting literature searches of reported OCs and their parameters.}. We advise users of the catalogue to keep an eye on our blog, where we will post about any known issues with the catalogue that appear after this paper, following a similar concept to the \gaia{} data release known issues pages.


\subsection{Known limitations}

\subsubsection{Distance estimates}

During the preparation of this work, we noticed that many clusters appear to have skewed distributions of stars in parallax, which in turn will bias our simple distance estimates that assume member stars' parallaxes are Gaussian distributed. Based on measures of skew and kurtosis, we estimate that around 20\% of the sample contains skewed or otherwise non-Gaussian parallax distributions. These skews are normally (but not always) in the direction of lower parallax, potentially causing our distance estimates to be biased to higher values -- particularly for small or low-significance clusters that are on the edge of detectability.

This likely originates from two possible reasons. Firstly, it is easier to assign stars as members of a cluster when their parallax is as different as possible to the field stars around them. The distribution of parallaxes in the background field is usually a skewed distribution, skewed towards low parallaxes. The inverse of this skew probably imprints itself on the cluster's parallax distributions, with the added complicating factor that our clustering is performed in 5D, so the interdependence of background field star parallax on proper motion is also important. This effect may have been present in cluster catalogues before this work, although the improved astrometric quality of \gaia{} DR4 may make this more noticeable. Secondly, the non-linear transform we apply to parallaxes before clustering in Sect.~\ref{sec:cluster-recovery:metric} may also cause a skew in recovered parallax distributions, biasing towards low parallaxes where the gradient of the transform $\varpi \to \varpi \cdot |\varpi |$ is lowest, particularly for stars with high uncertainties. We believe this to be an acceptable trade-off in return for a significantly improved distant cluster recovery rate.

We leave an improved treatment of cluster distances to future work, and caution users that, particularly for small clusters with $d>5$~kpc, numerous non-intuitive distance systematics are likely to be in our catalogue. We will also attempt to go beyond the simple maximum likelihood method of this work and \cite{HuntReffert_2023} and derive distances in a generally more rigorous way.

\subsubsection{Completeness of sparse local associations}

We caution that the presented catalogue is incomplete for sparse, spatially extended young associations in the solar neighbourhood. We compared our cluster memberships with those of the MOCA database \citep{2026Gagne}, considering only bona fide and high-likelihood members with Gaia DR3 source identifiers. For the  $\beta$~Pictoris, AB Doradus, Argus, Columba, Octans, and TW Hydrae associations, only 2.6-6.3\% of their members are found in any CCATS cluster. This fraction increases to 24\% for Carina and 33\% of Tucana-Horologium, reaching 65\% and 71\%  for $\epsilon$~Chamaeleontis and the Hyades, respectively. We therefore recommend complementing CCATS with dedicated membership catalogues when studying nearby young associations.

\subsubsection{Remaining incorrect cluster tags or crossmatches}

To the best of our ability, we have attempted to remove extragalactic contaminants from our sample through different strategies. It is nevertheless the case that our strategies rely on \gaia{} DR4 quasar classifications and the success of our matches against LVDB entries, which are not guaranteed in completeness. Likewise, a full treatment of the boundedness of clusters in our sample (as in \citetalias{HuntReffert_2024}) is beyond the scope of this work, and our \texttt{o} and \texttt{a} cluster classifications are hence mostly preliminary. We caution users against taking object classifications in this work as the final word on the types of different objects. We would be delighted to receive correspondence from the community about any incorrect crossmatches or object types, and will incorporate them into future versions of the CCATS catalogue.

In addition, detecting GCs in the LMC, the SMC, and the Sagittarius dwarf galaxy was not a planned goal of this work. We are pleasantly surprised that PANLEO could detect so many so effectively, but we stress that particularly for objects outside of the Milky Way, our assigned catalogue names and types will be less reliable and may need to be iterated upon in future work.

\section{Conclusions and future outlook}\label{sec:conclusions}

In this work, we have presented the first version of the Catalogue of Clusters, Associations, and Tidal Streams. Using a newly developed clustering algorithm and various novel data preprocessing strategies, we have created a catalogue of \TotalClusters{} from \gaia{} DR4, of which, after an extensive extragalactic cleaning step, 11\,937 are likely to be in the Milky Way, of which 7\,058 are high-quality clusters with a significance $s>4$.

The core methodological success of this work is our new clustering algorithm, PANLEO. Compared to \citetalias{HuntReffert_2023}'s approach based on HDBSCAN, PANLEO requires almost no human input or catalogue cleaning to arrive at a clean cluster solution of almost one billion stars in \gaia{} DR4. We plan to open-source the algorithm and present it in a dedicated paper as soon as possible, and we expect that it will have applications across areas of astronomy.

Furthermore, our novel approach using projected parallaxes appears to have provided a major increase to our sensitivity to distant objects. This is clear in our recovery rate of LMC and SMC clusters: without setting out to make a cluster catalogue of the LMC and SMC, we nevertheless identify 356 clusters (110 with $s>4$) even at a distance of $\sim${}50~kpc from the Sun, in addition to 25 known Milky Way dwarf galaxies. A little closer to home, most of our new candidate OCs in the Milky Way are at relatively high distances, reflecting both the methodological increase in sensitivity to distant objects and the sensitivity increase provided by \gaia{} DR4's astrometric precision improvements.

As the largest ever single homogeneous and deduplicated sample of star clusters, associations, globular clusters, stellar streams, and dwarf galaxies in the Milky Way, our results provide a goldmine for studies of Galactic structure and of the clusters and streams in the Milky Way system, all across a wide range of scales. For studies of stellar populations themselves, \gaia{} DR4's improved astrometry transforms many previously sparse or contaminated clusters into significantly richer and more cleanly defined objects than \gaia{} DR3. From variables to binary stars, the many \gaia{} DR4 data products available for member stars in our catalogue offer many exciting avenues for investigation.

Work on the \gaia{} DR4 instalment of CCATS is only just beginning. Future improvements include a more targeted search for streams, improved and extended cluster parameters, and targeted searches within star-forming regions. Improvements are even likely possible within the local 100~pc, where nearby young associations are often sparse and extend over large areas of the sky. Dedicated searches that take spherical coordinate projection effects into account could build a much more complete census of the immediate solar neighbourhood.

While this work has focused on \gaia{} DR4, a core goal of the CCATS project is to maintain a multi-survey catalogue for the benefit of the wider community. Upcoming datasets including the Roman GPS or the LSST will offer even more opportunities to extend and improve our knowledge of the Milky Way's stellar groups. Countless possibilities to link these datasets with \gaia{} for even better science will be sure to present themselves. The future appears bright for Galactic astronomy over the coming decade, and we hope to provide the community with a key resource and utility to help this to happen.


\begin{acknowledgements}
ELH thanks Sebastian Ratzenböck for helpful discussions. JA, AR, MPG, SH, and EM acknowledge funding by the European Union (ERC, ISM-FLOW, 101055318), we acknowledge funding from the European Research Council (ERC) under the European Union’s Horizon 2020 research and innovation programme (Grant agreement No. 851435). This work has made use of data from the European Space Agency (ESA) mission {\it Gaia} (\url{https://www.cosmos.esa.int/gaia}), processed by the {\it Gaia} Data Processing and Analysis Consortium (DPAC, \url{https://www.cosmos.esa.int/web/gaia/dpac/consortium}). Funding for the DPAC has been provided by national institutions, in particular the institutions participating in the {\it Gaia} Multilateral Agreement. This work has made use of the Local Volume Database\footnote{\url{https://github.com/apace7/local_volume_database}}\citep[][v1.1.3]{Pace_2025}.
Aside from those mentioned in the text, this work made use of the following software packages: \texttt{astropy} \citep{astropy:2013,astropy:2018,astropy:2022,astropy_21262391}, \texttt{matplotlib} \citep{Hunter:2007}, \texttt{numpy} \citep{numpy}, \texttt{pandas} \citep{mckinney-proc-scipy-2010,pandas_21500199}, \texttt{python} \citep{python}, \texttt{scipy} \citep{2020SciPy-NMeth,scipy_22051554}, \texttt{ArviZ} \citep{arviz_2019,ArviZ_21885631}, \texttt{astroquery} \citep{2019AJ....157...98G,astroquery_17163526}, \texttt{Cython} \citep{cython:2011}, \texttt{gala} \citep{gala_JOSS}, \texttt{galstreams} \citep{Mateu_2023}, \texttt{h5py} \citep{collette_python_hdf5_2014}, \texttt{NetworkX} \citep{networkx}, \texttt{scikit-learn} \citep{scikit-learn,sklearn_api,scikit-learn_20510517}, \texttt{tqdm} \citep{tqdm_22705034}, and \texttt{xarray} \citep{hoyer2017xarray}. The following features of \texttt{gaiaunlimited} were used: Empirical DR3 survey selection function \citep{Cantat-Gaudin+2023:2023AA...669A..55C}.
This work made use of the Gaia selection function tools from \texttt{gaiaunlimited}.
Some of the results in this paper have been derived using \texttt{healpy} and the HEALPix package\footnote{http://healpix.sourceforge.net} \citep{Zonca2019, 2005ApJ...622..759G,healpy_21515745}
Software citation information aggregated using \texttt{\href{https://flatironinstitute.github.io/software-citation-station/}{The Software Citation Station}} \citep{software-citation-station-paper,software-citation-station-zenodo}.
\end{acknowledgements}

%

\bibliographystyle{aa}
\bibliography{references}

\begin{appendix}

\nolinenumbers

\section{Cluster parameter calculation}\label{app:parameters}

Our full pipeline provided a total of \TotalClusters{} for further analysis. As a final step in creating the catalogue, we calculated a number of useful fundamental cluster parameters, of which some comments follow on the more involved steps. One minor note is that we include two estimates of a cluster's position: the median position (labelled as \texttt{l}, \texttt{ra}, etc.) and the mean position (labelled as e.g. \texttt{l\_mean}). In general, median position should usually be preferred as it is less sensitive to outliers, but we include mean positions as well as they can be more useful in some cases with (disk) streams.

To calculate distances, we used the maximum likelihood method of \cite{Cantat-GaudinJordi_2018}. We calculate distances only using stars with a membership probability $p_\text{memb}>0.5$. We apply the tentative parallax bias correction of \citet{Lindegren_2026} and restrict ourselves to main \gaia{} astrometric pipeline stars, for which the parallax bias is characterised. During the preparation of this work, we noticed potential biases in cluster membership lists where member stars with a parallax corresponding to a lower density of field stars (typically low parallaxes) seem to be more easily detected. These membership-level selection effects will bias cluster distances in this work, and likely already bias many other \gaia{}-era cluster distances. We discuss this effect more in Sect.~\ref{sec:recommended-use} and plan on working on a method for improved cluster distances in the near future. 

Next, we calculate mean cluster radial velocities, $RV_C$, using an uncertainty-aware technique similar to \citet{Soubiran_2018}. The cluster $RV_C$ is the inverse-variance weighted average of the radial velocities, $RV_i$, of the member stars,
\begin{equation}
    RV_c=\frac{\sum_i w_i RV_i}{\sum_i w_i},\quad w_i=\frac{1}{\epsilon_i^2},
\end{equation}
where $\epsilon_i$ is the RV uncertainty of the i-th star. The weighted standard deviation of the velocities (external error) is
\begin{equation}
    \sigma_{RV}=\sqrt{\frac{N}{N-1}\frac{\sum_i w_i (RV_i-RV_c)^2}{\sum_i w_i}}
\end{equation}
with $N$ being the number of member stars used to calculate the cluster RV. The weighted mean uncertainty (internal error) is
\begin{equation}
    I=\langle \epsilon \rangle =\frac{\sum_i w_i \epsilon_i}{\sum_i w_i}.
\end{equation}
The uncertainty of the mean velocity is now defined as the larger of the two standard errors $\sigma_{RV}/\sqrt{N}$ and $I/\sqrt{N}$ \citep{Jasniewicz_1988}. Additionally, only RVs for stars with membership probabilities $p>0.5$ were used for the calculations.

This results in mean cluster radial velocities for 9\,124 clusters ($\sim73\%$) with a mean standard deviation $\sigma_{RV}=18.37\,\mathrm{km\,s^{-1}}$ (median $6.38\,\mathrm{km\,s^{-1}}$) and a mean RV uncertainty of $8.71\,\mathrm{km\,s^{-1}}$ (median $2.8\,\mathrm{km\,s^{-1}}$). There are 5\,502 clusters ($\sim44\%$) for which at least three members were used to calculate the cluster RVs, with $\sigma_{RV}=16.04\,\mathrm{km\,s^{-1}}$ (median $6.47\,\mathrm{km\,s^{-1}}$) and a mean uncertainty of $6.31\,\mathrm{km\,s^{-1}}$ (median $2.01\,\mathrm{km\,s^{-1}}$),
as well as 4\,665 clusters ($\sim37\%$) with at least four members, that show a mean standard deviation $\sigma_{RV}=14.87\,\mathrm{km\,s^{-1}}$ (median $6.39\,\mathrm{km\,s^{-1}}$) and a mean uncertainty of $5.09\,\mathrm{km\,s^{-1}}$ (median $1.78\,\mathrm{km\,s^{-1}}$).

\section{Preliminary object classifications}\label{app:preliminary-types}

\begin{figure}[h]
    \centering
    \includegraphics[width=\columnwidth]{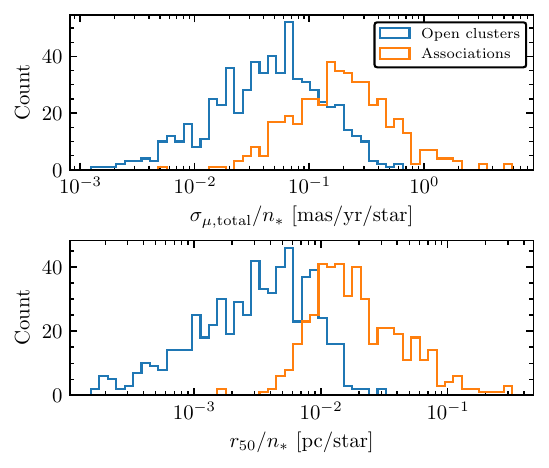}
    \caption{\emph{Top:} total proper motion divided by the number of member stars in a cluster, shown for objects matched by final name to \citetalias{HuntReffert_2024} and within 1~kpc. Lines are colour-coded based on object type assigned in \citetalias{HuntReffert_2024} (with their moving groups renamed to associations, as is the convention in this work). \emph{Bottom:} as above, but showing $r_{50}$ divided by number of member stars.
    \label{fig:classifier_oc_a}}
\end{figure}

Using the available literature crossmatches, we provide a preliminary object classification for all CCATS clusters. We adopt literature catalogue cluster classifications and assign classifications to catalogues manually as follows.

From \citetalias{HuntReffert_2024} and \citetalias{GaiaCollaborationCastro-Ginard_2026}, we adopted the type tags for globular (\texttt{g}) and open (\texttt{o}) clusters, and relabelled the moving group (\texttt{m}) specifier as associations (\texttt{a}). We also adopt tags for entries that \citetalias{HuntReffert_2024} rejected due to being too distant, that were flagged as extragalactic (\texttt{e}), or flagged as dwarf galaxies (\texttt{d}), according to the catalogue's notes column, where applicable. The \citetalias{Pace_2025} catalogue is divided into tables by object type: we tagged all entries outside the Milky Way and its satellites as \texttt{e}, and the remaining entries of its globular cluster and dwarf galaxy tables as \texttt{g} and \texttt{d}, respectively. Catalogues containing only one type of object receive a fixed tag: \texttt{g} for \citetalias{VasilievBaumgardt_2021} clusters, \texttt{o} for \citetalias{PerrenPera_2023} entries, \texttt{a} for the Scorpius-Centaurus \citepalias{RatzenbockGrossschedl_2023a} and Orion clusters \citepalias{RottensteinerRatzenbock_2026}. We did not assign tags to the \citetalias{He_2026} and \citetalias{OliverBuck_2026} catalogues as neither provides its own type classification. As \citetalias{Bica_2008} contains no specific cluster type tags, we manually classified all detected clusters in the SMC and LMC based on literature searches or CMD classification by eye, classifying 74 of them as GCs and the rest as OCs.

Each CCATS cluster inherits the tag associated with its final literature name, while the tags of all other linked entries are preserved for reference. Additionally, we flagged a cluster as galactic if its final name does not correspond to a \citetalias{Bica_2008} entry, a \citetalias{Pace_2025} galaxy or object hosted by another galaxy, or an \citetalias{HuntReffert_2024} entry rejected as a Milky Way cluster. The quasar (QSO)-groups determined via the \emph{Gaia} DSC flag received a \texttt{q} tag. A second flag \texttt{smc\_lmc} indicates CCATS clusters that lie in the LMC, SMC, or the bridge structure between them. We manually added an additional 19 clusters to our SMC/LMC sample that were clearly associated with the bridge. These flags additionally required $\varpi \leq 0.2$\,mas for the CCATS cluster. Finally, we flag seven GCs in the Sagittarius dwarf with \texttt{sagittarius=True}.

For new Galactic clusters detected in this work that hence do not have a type, we investigated different empirical methods to provide preliminary object classifications. For instance, \cite{Cantat-GaudinAnders_2020} proposed radius and proper motion dispersion cuts to distinguish OCs from sparser non-real structures or associations. However, \citetalias{HuntReffert_2023} found these criteria too permissive, sparking \citetalias{HuntReffert_2024}'s use of more technical criteria based on Jacobi radii. Matching against the catalogue with object types derived by mass function fitting of \citetalias{HuntReffert_2024}, we found that total cluster proper motion dispersion and median radius $r_{50}$, each divided by the number of stars in each cluster, correlated strongly with \citetalias{HuntReffert_2024}'s bound cluster definition.

We investigated possible correlations between simpler criteria and the classifications in \citetalias{HuntReffert_2024}, finding that dividing the total proper motion dispersion $\sigma_{\mu,\text{total}}=\sqrt{\sigma_{\mu_{\alpha^*}}^2+\sigma_{\mu_\delta}^2}$ or the radius containing 50\% of member stars $r_{50}$ by the number of stars in the cluster $n_*$ appeared to correlate strongly with the object classifications in \citetalias{HuntReffert_2024} (Fig.~\ref{fig:classifier_oc_a}). As a simple and interpretable model, we fit a \texttt{scikit-learn} \texttt{LogisticRegression} classifier to the features $\{ \sigma_{\mu_{\alpha^*}},\,\sigma_{\mu_{\delta}},\, r_{50}, r_\text{total}, \, d_{50} \}$ for all clusters also in \citetalias{HuntReffert_2024} and predicted the probability that a given cluster would be classified as an OC. The classifier achieved a (balanced for class imbalance) accuracy of 93.5\%, with much of the overlap seeming to correspond to objects that are less certainly bound in \citetalias{HuntReffert_2024}. We use these classifications to estimate a tag \texttt{o} or \texttt{a} for all new clusters, and we include the classifier's output as a column called \texttt{tentative\_boundedness\_probability} in the final catalogue.

\section{Example science cases}

\begin{figure*}
    \centering
    \includegraphics[width=\linewidth]{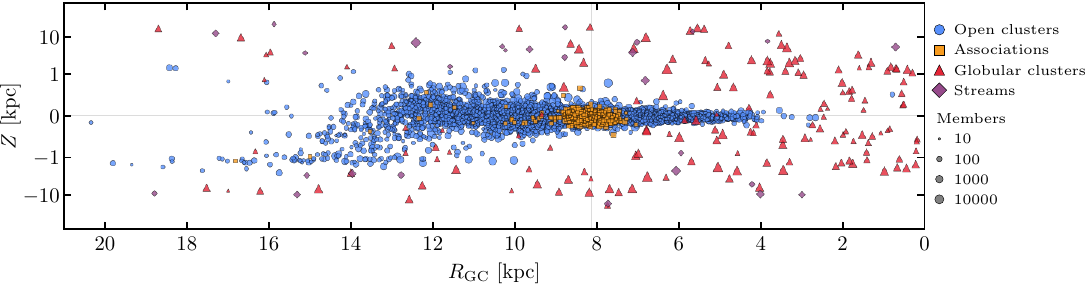}
    \caption{Height above the Galactic plane, $Z$, against Galactocentric radius, $R$, for
clusters with a significance above 4. Colours and symbols show the object class, and the symbol size shows the number of member stars. Classes come from the literature where
available, and otherwise from our classification model. The vertical line marks the solar circle
($R = 8.122$~kpc), and the Galactic centre is on the right.}
    \label{fig:GC_radius_type}
\end{figure*}

CCATS clusters trace a wide range of Galactic environments (Fig.~\ref{fig:GC_radius_type}). However, despite their large-scale benefit to Galactic structure science, many other areas carry benefits.

\subsection{Cluster memberships and new detections}\label{sec:results:memberships}

\begin{figure*}
    \centering
    \includegraphics[width=\linewidth]{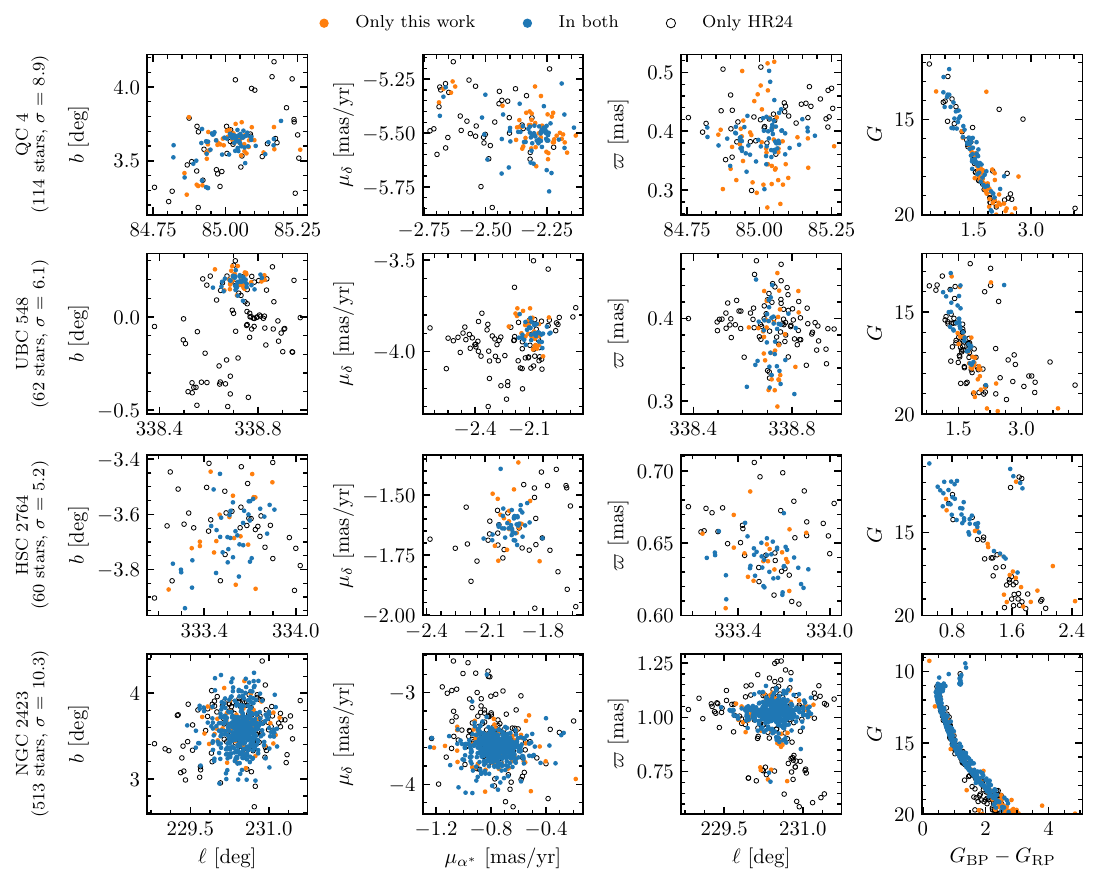}
    \caption{
    Membership list comparisons between this work and the catalogue of \citetalias{HuntReffert_2024}, using clusters selected at random. Stars assigned as members by this work are plotted in orange, overlapping members are highlighted in blue, and members only reported by \citetalias{HuntReffert_2024} are plotted with empty black circles. The first three columns compare the astrometry of cluster members in Galactic coordinates, proper motions, and parallax as a function of $\ell$. The final column compares colour-magnitude diagrams of each resulting membership list. Only clusters with $s>5$ and a minimum member probability $\geq0.1$ are shown. 
    }
    \label{fig:random_cluster_visualization}
\end{figure*}
\begin{figure*}[!h]
    \centering
    \includegraphics[width=\linewidth]{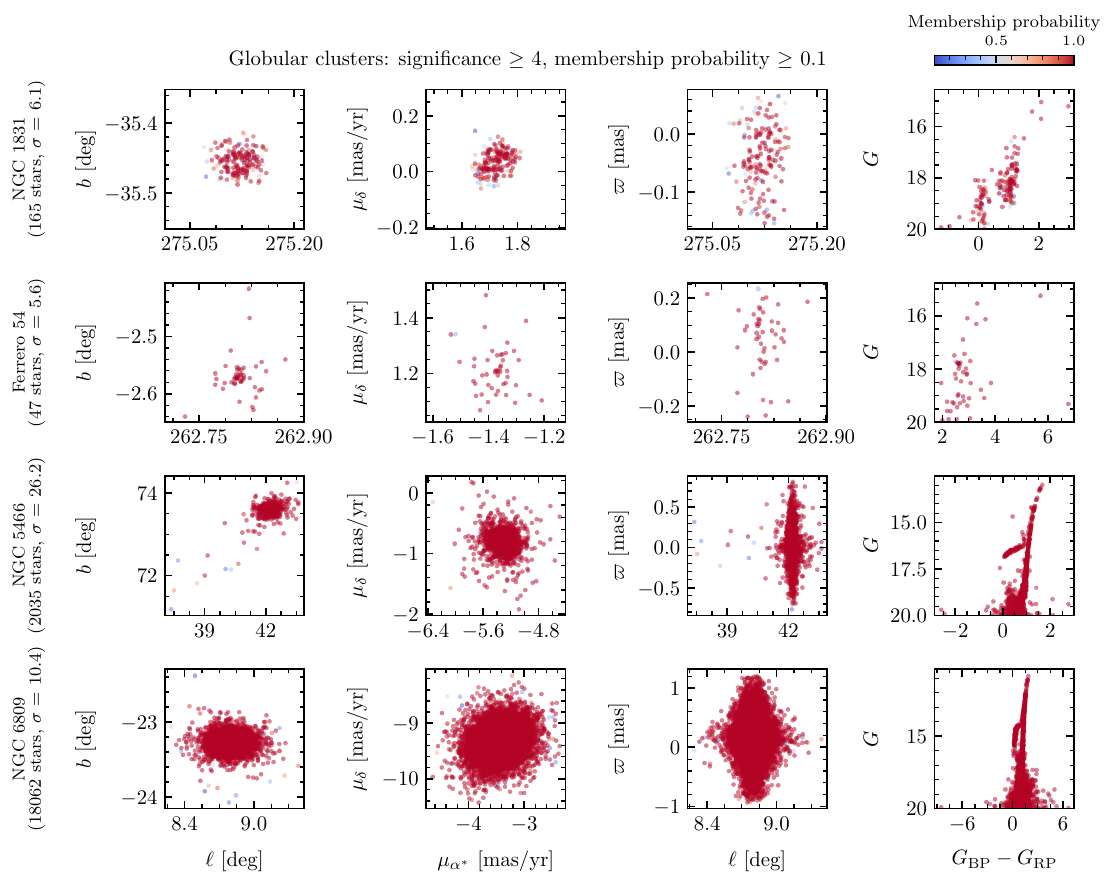}
    \caption{
    Same as Fig.~\ref{fig:random_cluster_visualization} but for clusters with type \texttt{g} (globular) selected at random. Only clusters with $s>4$ and a minimum member probability $\geq0.1$ are shown. 
    }
    \label{fig:random_globular_cluster_4s}
\end{figure*}
\begin{figure*}[!h]
    \centering
    \includegraphics[width=\linewidth]{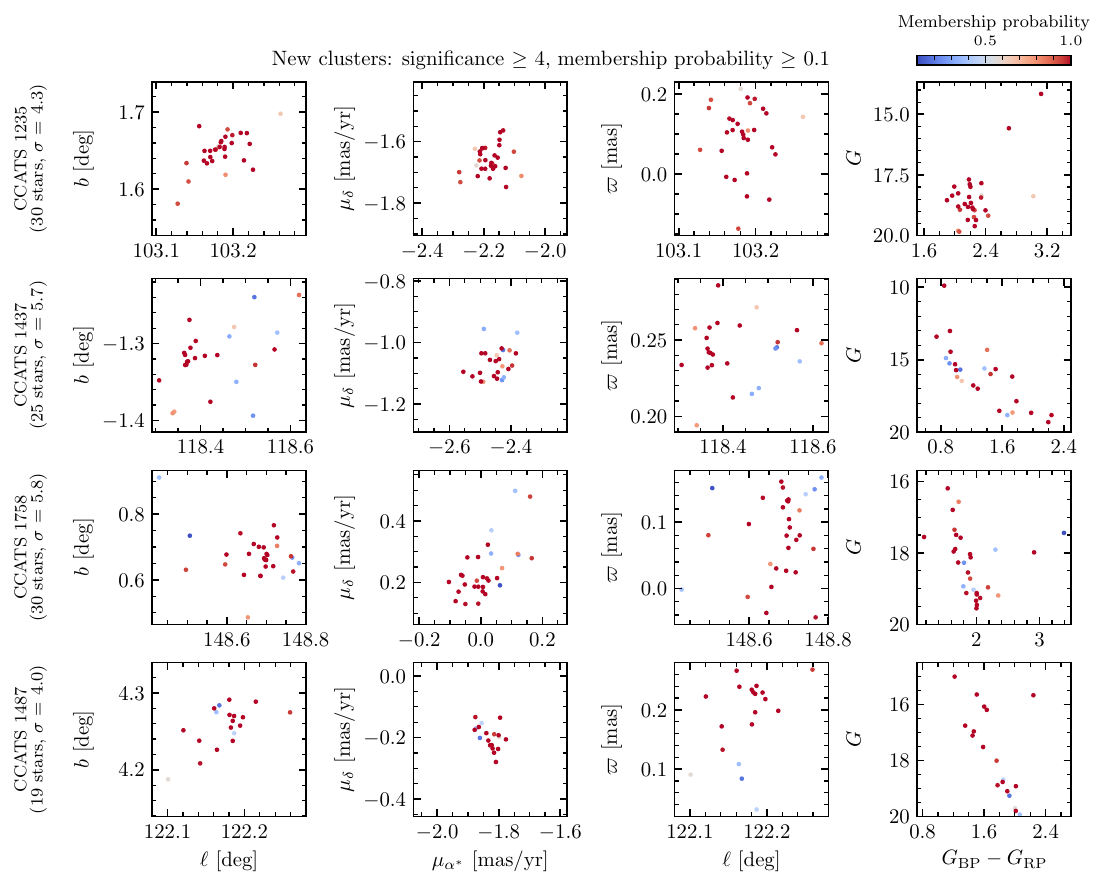}
    \caption{
    Same as Fig.~\ref{fig:random_cluster_visualization} but for newly detected clusters selected at random. Only clusters with $s>4$ and a minimum member probability $\geq0.1$ are shown. 
    }
    \label{fig:random_new_cluster_4s}
\end{figure*}

A random selection of four clusters with membership comparisons between this work and \citetalias{HuntReffert_2024} is shown in Fig.~\ref{fig:random_cluster_visualization}. Focusing on globular clusters, we show a random selection of type \texttt{g} clusters in Fig.~\ref{fig:random_globular_cluster_4s}. For new cluster detections, examples with $s>4$ are shown in Fig.~\ref{fig:random_new_cluster_4s}. All aforementioned figures generally show CCATS as being photometrically deeper, more complete at the faint end of cluster memberships, and cleaner than \citetalias{HuntReffert_2023}.

\subsection{Tidal tails and streams}\label{sec:results:tails-streams}

\begin{figure}[t]
    \centering
    \includegraphics[width=\columnwidth]{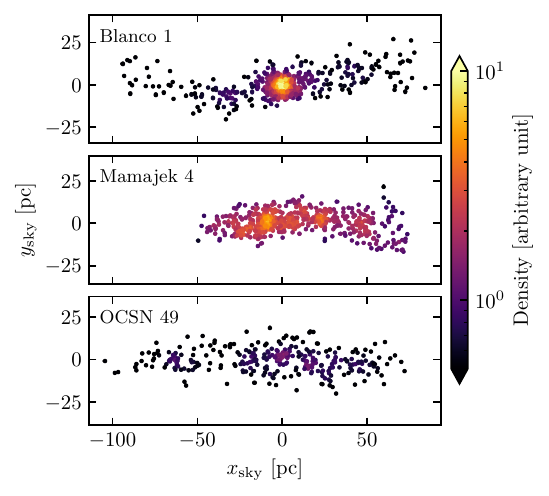}
    \caption{Evolution of OCs into disk streams as shown by three exemplary clusters. Clusters are shown in tangential on-sky Cartesian coordinates and are ordered from the cluster with the densest to the weakest core. Points are shaded based on the inverse of their 10\textsuperscript{th} nearest neighbour distance, which is a proxy for density in arbitrary units.
    \label{fig:disk_streams}}
\end{figure}

Owing to the $\approx${}$\,2.8\times$ increase in proper motion precision of \gaia{} DR4 relative to DR3 \citep{GaiaCollaborationBrown_2026}, the CCATS catalogue is a goldmine for studies of disk streams and the dynamical evolution of OCs. Figure~\ref{fig:disk_streams} shows three nearby clusters ordered in decreasing order of core density: Blanco~1, a middle-age OC below the disk detected with almost 100~pc-long tidal tails in each direction away from its core; Mamajek~4, a more dynamically evolved cluster with an asymmetrically detected tail and little remaining signature of a core; and OCSN~49, a cluster originally catalogued as an OC but that appears much more compatible with being a disk stream analogous to those of \cite{RatzenbockAlves_2025}. Within 1~kpc, 171 objects with $s>4$ have a total radius of over 25~pc \citep[which is otherwise far higher than for OCs usually,][]{Cantat-GaudinAnders_2020}, implying that a large sample of disk streams, clusters with tidal tails, and extended associations is ready for analysis within this CCATS release.

As described in Sect.~\ref{sec:xmatch}, some clusters in CCATS are labelled as `splinter' objects of known clusters, often corresponding to tidal tails that were split into multiple components. In some cases, these split tidal tail segments may be genuine cases of epicyclic overdensities in tails of clusters on at least slightly eccentric orbits \citep{KupperKroupa_2010,KupperLane_2012}, which would need to be recombined with possible parent clusters, potentially by matching their orbits as is common for halo streams \citep{BonacaPrice-Whelan_2025}. In other cases, these seem like erroneous splits, possibly due to some tails being larger than the size of clustering fields used in this work. This catalogue hence also serves as an ideal input list to search for extended structures around known local clusters and extend the disk stream census.



\subsection{The \emph{Gaia} DR4 goldmine in cluster memberships}\label{sec:results:membership}

Cluster membership offers a unique insight into the age, distance, and chemical composition of member populations, rendering it a valuable laboratory for studying specific classes of stars, such as variable stars. \cite{andersonBirdsEyeView2025} demonstrated this with \gaia{} DR3 variables, showing how clusters and variable stars can be mutually informative. With nearly twice the baseline and more than double the number of best class sources \citep{chornayGaiaDataRelease2026SVC}, \gaia{} DR4 \citep{GaiaCollaborationBrown_2026} offers a far richer perspective. 

As a first exploration, we crossmatched the recovered cluster members against the \gaia{} DR4 variables and investigated those members who have a Non-Single Stars (NSS) solution. In total, 389\,869 members in 11\,778 clusters are flagged as variable by the General Variability Detection (GVD) module \citep{GaiaDataRelease2026_GVD}, with 190\,945 sources in 9\,320 clusters being assigned a variability class according to the \texttt{phot\_variable\_best\_class} label. In addition, 26\,543 members in 4\,886 clusters have an NSS solution. 

Of particular interest are the 2\,047 RR Lyrae, 495 $\delta$ Scuti/SX Phoenicis, and 436 Cepheids, of which 471 RR Lyrae and 309 Cepheids are extragalactic and belong to Local Group galaxies other than the Milky Way, including its dwarf satellites. Furthermore, the galactic sample of OCs contains 72 Cepheids with a membership probability greater than 0.5, which would translate to an increase of $\sim 67\%$ compared to the 43 OC Cepheids in \cite{Wang_2024}, although a greater level of membership analysis is lacking for this sample. 

These results provide a general overview of what \gaia{} DR4 offers for cluster members. A more in-depth analysis of the individual variables and NSS solutions is beyond the scope of this paper. Nevertheless, the large number of classified sources within the members points to the potential that this sample has for future studies. 


%

\section{Stellar Streams}

\begin{figure}[!h]
    \centering
    \includegraphics[angle=90,width=0.5\textwidth,height=0.88\textheight,keepaspectratio]{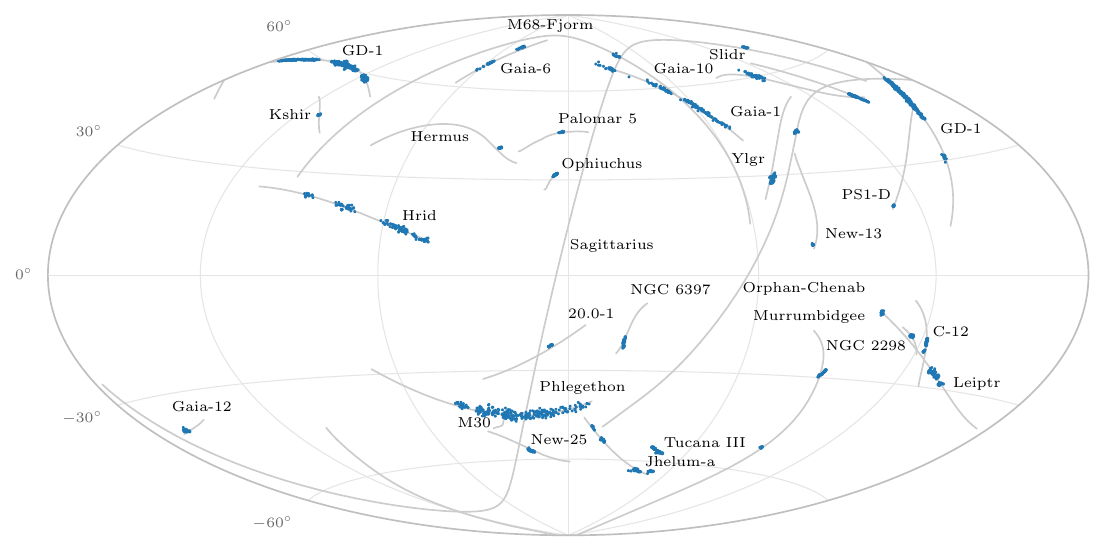}
    \caption{
     CCATS members associated with 28 known Galactic stellar streams. They were identified through a crossmatch with the \texttt{galstreams} library that comprises ${\sim}$140 Galactic stellar streams \citep[][]{Mateu_2023}. No significance cuts were applied.
    }
    \label{fig:stellar_streams_comp}
\end{figure}

Figure~\ref{fig:stellar_streams_comp} shows an all-sky view of the cluster matches to 28 streams of the \texttt{galstreams} library.


\end{appendix}
\end{document}